\documentclass[twocolumn]{aastex631}
\graphicspath{{./}{figures/}}

\usepackage{xcolor}

\usepackage{amsmath}
\usepackage{xcolor}

\newcommand{\del}[1]{\textcolor{magenta}{{\iffalse{#1}\fi}}}

\usepackage[mathlines]{lineno}

\makeatletter
\renewcommand{\appendix}{%
  \setcounter{section}{0}%
  \renewcommand{\thesection}{\Alph{section}}%
  \renewcommand{\thesubsection}{\Alph{section}.\arabic{subsection}}%
}
\makeatother

\begin{document}

\title{Detached Black Hole–White Dwarf Binaries Formed Through the Isolated Binary Evolution Channel}

\author[0009-0001-2936-0355]{Yi Zhang}
\affiliation{School of Science,Qingdao University of Technology,Qingdao 266525,People’s Republic of China;chenwc@pku.edu.cn}

\author[0000-0002-9739-8929]{Kun Xu}
\affiliation{School of Science,Qingdao University of Technology,Qingdao 266525,People’s Republic of China;chenwc@pku.edu.cn}
\author[0000-0002-0785-5349]{Wen-Cong Chen}
\affiliation{School of Science,Qingdao University of Technology,Qingdao 266525,People’s Republic of China;chenwc@pku.edu.cn}



\begin{abstract}
Compact detached black hole (BH)-white dwarf (WD) binaries could evolve toward ultracompact X-ray binaries, tidal disruption events, low-frequency gravitational-wave (GW) sources, and long gamma-ray bursts. In this work, we systematically investigate the progenitor properties and initial parameter space of detached BH-WD binaries formed through isolated binary evolution. Adopting the convection and rotation-boosted magnetic braking prescription, our detailed binary evolution models show that BH-MS binaries with $1.0-1.5~M_\odot$ donor stars and initial orbital periods near the bifurcation period can evolve toward compact detached BH-WD systems that can merge in a Hubble time, in which WDs' masses concentrate in a narrow range of $0.15-0.17~M_\odot$ due to the relation between orbital periods and He WDs' masses. BH-He star binaries with $0.32-2.3~M_\odot$ He stars and initial orbital periods of $0.04-10~\rm days$ can also evolve into compact detached BH-WD systems. Compared with the MS channel, BH X-ray binaries evolved from the He star channel can appear as ultraluminous X-ray sources and evolve into compact detached BH-WD systems with massive WDs. Compact detached BH-WD systems evolved from these two channels could appear as low-frequency GW sources detected by LISA, in which those sources from the He star channel have relatively high signal-to-noise ratios. Measuring the chirp mass can accurately constrain the masses of the BHs within 10\% in some compact detached BH-WD systems that evolved from the MS channel.

\end{abstract}



\section{Introduction} 
\label{sec1}

In low-mass X-ray binaries, a peculiar population with extremely short orbital periods (usually shorter than 90 minutes) was named as ultracompact X-ray binaries (UCXBs), in which a neutron star (NS) or a black hole (BH) accretes mass from a hydrogen-poor donor star \citep{nels86,nele10}. In the Galaxy, X-ray observations identified 20 UCXBs in high confidence, including 11 persistent sources and 9 transient sources \citep{arma23}. Among the confirmed UCXBs, the only BH UCXB candidate is X9 in globular cluster 47 Tucanae, which was generally thought to be a BH accreting mass from a white dwarf (WD) in an orbit of 28.2 minutes \citep{mill15,bahr17,chur17,tudo18}. Recently, M31 UCXB-1 discovered in the bulge of M31 was also proposed to be a mass-transferring BH-WD system in a compact orbit of 7.7 minutes \citep{zhan24,ma26}.

Through isolated binary evolution, there exist three classic evolutionary channels to form BH UCXBs \citep[for a review, see also][]{wang26}, as follows: the WD channel \citep{xuan25,yang25}, the He star channel \citep{qin24}, and the evolved main sequence (MS) star channel \citep{qin23}. Among these three channels, detached BH-WD systems are related to the other two channels because they could evolve from BH-MS or BH-He star binaries. 

Meanwhile, detached BH-WD systems may be related to some important astrophysical phenomena. Some BH-WD binaries can evolve toward UCXBs through stable mass transfer \citep{haaf12}. Long-duration gamma-ray bursts were proposed to be triggered by the merger of detached BH-WD systems, which has a merger rate of $\sim10^{-6}~\rm yr^{-1}$ per galaxy \citep{frye99}. A BH-WD system can evolve into a semi-detached system with unstable and extremely violent accretion, resulting in long gamma-ray bursts without supernova association \citep{dong18}. When a carbon-oxygen WD passes or orbits near a BH, the relativistic compression can trigger a thermonuclear runaway by enhancing the central density and could produce type I supernovae \citep{wils04}.  The merger of a WD with an NS or BH can cause nuclear-dominated accretion and subluminous type I supernovae \citep{metz12}. Due to gravitational wave (GW) radiation, BH-WD systems can eventually evolve toward tidal disruption events \citep[TDEs,][]{kawa18,frag20,yang25}. Before TDEs, those detached BH-WD binaries with tight orbits also emit low-frequency GW signals that can be detected by LISA \citep{amar23}. Recently, \cite{zhan26} found that detached BH-WD systems could evolve into BH UCXBs that can appear as ultraluminous X-ray sources and low-frequency GW sources with high signal-to-noise ratios prior to TDEs.

Detached BH-WD binaries can be assembled dynamically in dense stellar environments. In globular clusters (GCs), a BH could tidally capture a WD through a physical process in which substantial tidal deformation consumes a part of the orbital kinetic energy, resulting in the formation of a bound BH-WD system \citep{fabi75}. However, tidal captures are‌ negligible for interactions between a BH and a WD \citep{ivan10}. A close encounter between a BH and an existing WD binary could cause the BH to replace the other component apart from the WD, i.e., exchange encounters \citep{hut84}. A physical collision between a BH and a horizontal-branch star leads to a bound binary, after which the star’s envelope is ejected in an episode of common-envelope evolution and the stellar core evolves into a WD \citep{chur17}.  Numerical studies have shown that exchange interactions, physical collisions, and subsequent dynamical encounters may all contribute to the formation and evolution of BH-WD binaries.  In particular, BH-giant collisions have been suggested as an important pathway for producing compact or ultracompact BH-WD systems in GCs \citep{ivan10,chur17,xuan25,yang25b}. Furthermore, isolated binary evolution tends to form BH-WD systems with circular orbits, thus the dynamical formation process could be responsible for the formation of detached BH-WD binaries with eccentric orbits.

Through isolated binary evolution, the progenitors of detached BH-WD binaries could be BH-MS or BH-He star binaries. Some primordial binaries consisting of a $>25~M_\odot$ primary star and a $1-8~M_\odot$ secondary star can evolve into BH-MS binaries after a common envelope phase \citep{frye99}. Subsequently, BH binaries with wide orbits become BH-WD systems after the secondary has evolved off the MS and evolved into a WD. However, BH-MS binaries with initial orbital periods below the bifurcation period would evolve toward mass-transferring BH-WD systems rather than detached systems in the standard MB prescription \citep{qin23}. Similarly, NS-MS binaries with an extremely narrow range of initial orbital periods can evolve into detached NS-WD systems with orbital periods of $2-9~\rm hours$ in the standard MB prescription \citep{istr14}. Adopting the convection and rotation-boosted (CARB) MB prescription, \cite{yang25a} found that NS-MS binaries can evolve toward detached NS-WD systems with orbital periods of $2-9~\rm hours$ in a relatively wide range of initial orbital periods. Therefore, the CARB MB prescription should be beneficial to the formation of detached BH-WD systems \citep{yang25}. 

BH-He star binaries are generally thought to evolve from high-mass X-ray binaries, in which the hydrogen envelope of the donor star is fully stripped and a naked He star remains after the common envelope stage \citep{quas19}. A population-synthesis simulation predicted that there exist currently $\sim 200$ BH-He star binaries in the Galaxy \citep{lomm05}. In the He star channel, BH-He star systems with low-mass He stars and wide orbits can directly evolve into BH-WD binaries. He stars with initial masses below $2.5~M_\odot$ cannot experience iron core collapse because of the failure of silicon burning \citep{woos19}. As a consequence, He stars with initial masses of $1.6-1.9~M_\odot$ could evolve into CO WDs with a maximum mass of $1.05~M_\odot$, but massive He stars from $1.9$ to $2.4~M_\odot$ could produce ONe WDs \citep{woos19}.  A detailed binary evolution model indicates that those BH binaries with He stars of $1.2-1.8~M_\odot$ can ultimately evolve toward detached BH–WD systems \citep{qin24}. 

Recently, \cite{qin23} found that BH-MS binaries with initial orbital periods below the bifurcation period cannot evolve into detached BH-WD systems in the standard MB prescription.  \cite{qin24} performed a detailed binary evolution model in which BH–He star binaries evolve into UCXBs as LISA sources, rather than into detached BH–WD systems. \cite{yang25} investigated the formation of a BH UCXB with an orbital period of 7.7 minutes, which evolves from a detached BH-WD system with a low-mass WD. \cite{yang25a} explored the formation of detached neutron star-WD systems with orbital periods of $2-9~\rm hours$. Therefore, a systematic investigation on the progenitor properties and initial parameter space of detached BH-WD systems has been missing in the literature.

Employing a detailed binary evolution model, in this work we systematically investigate the progenitor properties and initial parameter space of detached BH-WD binaries evolved through the MS channel and He star channel. In section 2, we describe the stellar evolution code and the CARB MB prescription. Section 3 presents evolutionary examples, and the parameter spaces of detached BH-WD systems and their progenitors. Finally, we give a brief discussion and summary in Sections 4 and 5, respectively.

\section{Stellar Evolution Code and the CARB MB Prescription}
\label{sec2}
\subsection{Stellar evolution code}
To investigate the formation and evolutionary history of detached BH-WD systems, we utilize a binary update version in the Modules for Experiments in Stellar Astrophysics \citep[MESA, version r12115;][]{paxt11,paxt13,paxt15,paxt18,paxt19} to calculate the evolution of BH–MS and BH-He star binaries. At the beginning of the evolution, a binary system consisting of a BH with a mass of $M_{\rm bh} = 10~M_\odot$ and an MS companion star (or a naked He star) is assumed to exist in a circular and synchronized orbit. We regard the BH as a point mass and only model the nuclear synthesis and evolution of the MS star (or the He star) with solar composition (i.e., $X=0.7$, $Y=0.28$, and $Z=0.02$). For the He star, the initial composition is taken to be $98\%$ He and $2\%$ metallicity and its minimum mass is thought to be $0.32\,M_\odot$, below which central He burning ceases \citep{iben90,yung08,han02}. A detailed MESA model will proceed for each binary system until the system evolves into a detached BH-WD system in a Hubble time ($14~\rm Gyr$) or the time step attains a minimum time step limit. 

During and after He burning, Type 2 opacities are used for additional C/O burning. For stellar wind settings during the evolution of MS stars and He stars, we adopt the "Dutch" options with a scaling factor of $1.0$ in the schemes including $\it{hot\_wind\_scheme}$, $cool\_wind\_RGB\_scheme$, and $cool\_wind\_AGB\_scheme$ \citep{gleb09}. The ratio of the mixing length to the local pressure scale height is adopted to be $\alpha=2$. Our inlists are available at doi:\dataset[10.5281/zenodo.23394795.]{10.5281/zenodo.23394795}

Once the donor star fills the Roche lobe, the mass is transferred from the donor to the BH through the inner Lagrange point at a rate of $\dot{M}_{\rm tr}$. During the mass transfer, we adopt a non-conservative mass-transfer prescription with $\alpha = 0$, $\beta = 0.5$, and $\delta = 0$, where $\alpha$, $\beta$, and $\delta$ are the fractions of mass loss from the vicinity of the donor, the BH, and a surrounding circumbinary disk, respectively \citep{taur23}. Thus, the accretion rate of the BH is $\dot{M}_{\rm acc} = (1-\beta)\dot{M}_{\rm tr}$. In general, the mass-growth rate of the BH is thought to be limited by the Eddington accretion rate, which is given by
\begin{equation}
\dot{M}_{\rm Edd} = \frac{4\pi G M_{\rm bh}}{\kappa c \eta},    
\end{equation}
where $G$ is the gravitational constant, $\kappa$ is the Thomson-scattering opacity of electrons, $c$ is the speed of light in vacuum, and $\eta$ is the energy conversion efficiency of the accreting BH. Therefore, the mass-growth rate of the accreting BH is $\dot{M}_{\rm bh}=\min[\dot{M}_{\rm Edd}, (1-\beta)\dot{M}_{\rm tr}]$. The excess material in unit time
($\dot{M}_{\rm tr}-\dot{M}_{\rm bh}$) is assumed to be ejected from the vicinity of the BH, carrying away its specific orbital angular momentum. Furthermore, stellar winds from the donor star are thought to extract its specific orbital angular momentum. Since the efficiency of Bondi-Hoyle-like accretion is extremely low \citep{taur17}, the wind accretion onto the BH is ignored in the simulation. 

During the evolution of BH binaries with MS donor stars, three mechanisms of angular momentum loss are included. The total rate of angular momentum loss of BH binaries is
\begin{equation}
\dot{J} = \dot{J}_{\rm gr} + \dot{J}_{\rm ml} + \dot{J}_{\rm mb},
\end{equation}
where $\dot{J}_{\rm gr}$, $\dot{J}_{\rm ml}$, $\dot{J}_{\rm mb}$ are the rates of angular momentum loss due to gravitational radiation (GR), mass loss, and MB, respectively. If donor stars are He stars, the MB mechanism is not considered.

\subsection{CARB MB model} 
\label{sec2.1}
In the standard MB prescription, BH-MS binaries cannot evolve toward detached BH-WD systems with short orbital periods \citep{qin23}. However, BH-MS binaries were able to evolve toward detached BH-WD systems and UCXBs under the CARB MB prescription \citep{yang25}, which includes the influence of the stellar rotation on winds' speed, as well as the influences of the donor’s rotation and convective eddy turnover timescale on the surface magnetic field \citep{van19}. The CARB MB prescription is successful in reproducing the observed characteristics of persistent NS low-mass X-ray binaries and binary pulsars in the Galaxy \citep{van19,van21,deng21}. 

In the CARB MB prescription, the rate of angular momentum loss is given by \citep{van19}
\begin{equation}
\begin{aligned}
\dot{J}_{\rm mb} &= -\frac{2}{3} \dot{M}_{\rm w}^{-1/3} R^{14/3} \left(v_{\rm esc}^2 + 2\Omega^2 R^2 / K^2\right)^{-2/3} \\
&\quad \times \Omega_\odot B_\odot^{8/3} \left(\frac{\Omega}{\Omega_\odot}\right)^{11/3} \left(\frac{\tau_{\rm conv}}{\tau_{\odot,{\rm conv}}}\right)^{8/3},
\end{aligned}
\end{equation}
where $\dot{M}_{\rm w}$, $R$, $\Omega$, $v_{\rm esc}$, and $\tau_{\rm conv}$ are the wind-loss rate, radius, angular velocity, escape velocity, turnover time of convective eddies of the donor star, respectively; $K = 0.07$ is a constant fitted by a grid of numerical simulations \citep{vict15}. Furthermore, $\Omega_\odot \approx 3\times 10^{-6}~{\rm s}^{-1}$, $B_\odot = 1.0~{\rm G}$, and $\tau_{\odot,{\rm conv}} = 2.8\times 10^6~{\rm s}$ are the surface angular velocity, surface magnetic field, and convective overturn timescale of the Sun, respectively.

\section{Simulated Results} \label{sec3}
\subsection{Evolutionary examples}

To study the formation and evolutionary history of detached BH–WD systems, we perform detailed binary evolution models for two types of BH binaries as follows: (1) BH-MS binaries including an MS star with an initial mass of $1.5\,{M_\odot}$ in orbits with initial orbital periods in the range of $P_{\rm orb,i}=0.7-120~\rm  days$; (2) BH-He star binaries including a He star with an initial mass of $1.3\,{M_\odot}$ in orbits with an initial orbital-period range of $P_{\rm orb,i}=0.04-1.0~\rm  days$. 

Figure 1 shows the evolution of two types of BH binaries mentioned above in the orbital period versus the time passed since the onset of mass transfer ($t-t_{\rm rlof}$, where $t$ is the stellar age and $t_{\rm rlof}$ is the stellar age when the mass transfer initiates) diagram. In the MS channel, the efficient angular momentum loss due to the MB process drives their orbits to continuously shrink before donor stars fill their Roche lobes. When $P_{\rm orb,i}=0.7,0.9,1.12,15.85$, and $120~\rm days$, BH-MS binaries initiate mass transfer through Roche lobe overflow (RLOF) at $t_{\rm rlof}=0.71,1.48,2.10,2.66$, and $2.79~\rm Gyr$, respectively. Because of the smaller Roche-lobe radius, the donor star in a system with a shorter initial orbital period initiates mass transfer at a younger stellar age. During the evolution, the mass transfer from the less massive donor star to the more massive BH results in an orbital expansion effect, but the MB process causes an orbital decay effect. The orbital evolution fates of BH-MS binaries depend on the competition between these two effects. After the RLOF, all systems will first experience an orbital expansion stage because of the rapid mass transfer. Subsequently, orbital periods of three systems whose initial orbital periods are shorter than (or equal to) the bifurcation period ($1.12~\rm days$) continuously decrease because of the strong MB mechanism\footnote{During the evolution of low-mass X-ray binaries, the bifurcation period was defined as the longest initial orbital period that the systems evolve into UCXBs within a Hubble time \citep{tutu85,van05a,van05b}.}, which arises from the increase of stellar radii ($\dot{J}_{\rm mb}\propto R^{14/3}$, see also equation 3). In three BH-MS binaries with $P_{\rm orb,i}=0.9,1.12$, and $15.85~\rm days$, donor stars ultimately exhaust their H-rich envelope and remaining He cores decouple from their Roche lobes, resulting in the formation of detached systems. After the contraction and cooling phase of $\sim\rm Gyr$, those He cores evolve into He WDs and the corresponding systems become detached BH-WD systems. Because of short orbital periods, GR can drive those detached systems with initial orbital periods of $0.9-1.12~\rm days$ to initiate the second mass transfer through RLOF of WDs, giving rise to the formation of UCXBs in a Hubble time. It is worth noting that the mass transfer always proceeds in the BH-MS binary with $P_{\rm orb,i}=0.7~\rm day$. Furthermore, the simulation of the system with $P_{\rm orb,i}=120~\rm days$ reaches a minimum time step limit because of the formation of a massive CO core. It depends strongly on initial orbital periods whether or not BH-MS binaries can evolve into detached BH-WD systems. When initial orbital periods are in the range of $0.9 -81~\rm days$, BH-MS binaries can eventually evolve into detached BH-WD systems.

In the He star channel, the change of orbital periods is negligible because of the lack of MB before the RLOF. BH-He star binaries with $P_{\rm orb,i}=0.04,0.06,0.14,0.35$, and $1.0~\rm days$ initiate mass transfer at $t_{\rm rlof}=0.36,2.79,7.53,7.79$, and $7.88~\rm Myr$, respectively. Because of the weak GR, three systems with relatively long initial orbital periods ($P_{\rm orb,i}=0.14,0.35$, and 1.0 days) experience rapid orbital expansion after the mass transfer initiates. However, the orbits of two systems with relatively short initial orbital periods ($P_{\rm orb,i}=0.04$, and 0.06 days) gradually shorten under the strong orbital decay effect due to GR after the first RLOF. The system with $P_{\rm orb,i}=0.06~\rm day$ experiences a short-term detached stage, then begins an orbital expansion stage because of a high mass-transfer rate in the second mass-transfer stage. Similar to the MS channel, the system with the shortest orbital period ($P_{\rm orb,i}=0.04~\rm day$) always proceeds mass transfer and the simulation of another system with $P_{\rm orb,i}=1.0~\rm day$ reaches a minimum time step limit. Those systems with $P_{\rm orb,i}=0.06-0.35~\rm days$ can eventually evolve into detached BH-WD systems.

Figure 2 plots the evolution of two types of BH binaries in the orbital period versus donor-star mass diagram. In the MS channel, three donor stars develop He cores with masses of $0.15$, $0.17$, and $0.26~M_\odot$ in the systems with $P_{\rm orb,i}=0.90$, $1.12$, and $15.85~\rm days$ during the first mass transfer, respectively. Subsequently, the three donor stars decouple from their Roche lobes and ultimately evolve into WDs through a long-term contraction and cooling phase. Because of a longer timescale before the mass transfer, a longer initial orbital period tends to develop a more massive He core, resulting in the formation of a more massive WD. At a shorter orbital period, a more massive WD with a smaller radius initiates the second mass transfer and the corresponding system evolves into a UCXB. However, the system with $P_{\rm orb,i}=0.70~\rm day$ undergoes continuous mass transfer and eventually evolves into a BH UCXB with an extremely low-mass donor star and a short orbital period. 

In the He star channel, the relatively strong stellar winds cause substantial mass loss of donor stars before the RLOF. A longer initial orbital period gives rise to a larger amount of mass loss because of a longer timescale. Three systems with $P_{\rm orb,i}=0.06, 0.14$, and $0.35~\rm days$ can eventually evolve into detached BH-WD systems with CO WDs' masses of $0.68,0.82$, and $0.84~M_\odot$, respectively. Due to a longer timescale before the RLOF, the system with a longer initial orbital period develops a more massive CO core, eventually forming a more massive WD. After the onset of RLOF, the system with $P_{\rm orb,i}=0.04~\rm day$ always experiences mass transfer and the He-star mass decreases to $\sim0.31~ M_\odot$ when the code stops. Similar to the MS channel, the time step rapidly reaches the minimum time step limit in those systems with massive WDs due to the rapid change of central physical quantities of WDs in the simulation. After the system with $P_{\rm orb,i}=0.35~\rm day$ becomes a detached system, GR drives continuous orbital decay and the evolutionary track shows a vertical line because of a constant WD mass. On the contrary, the other detached BH-WD systems terminate their evolution due to the minimum timestep limit before the end of the intended evolution.

\begin{figure} 
\centering
\includegraphics[width=0.95\linewidth,trim={0 0 0 0},clip]{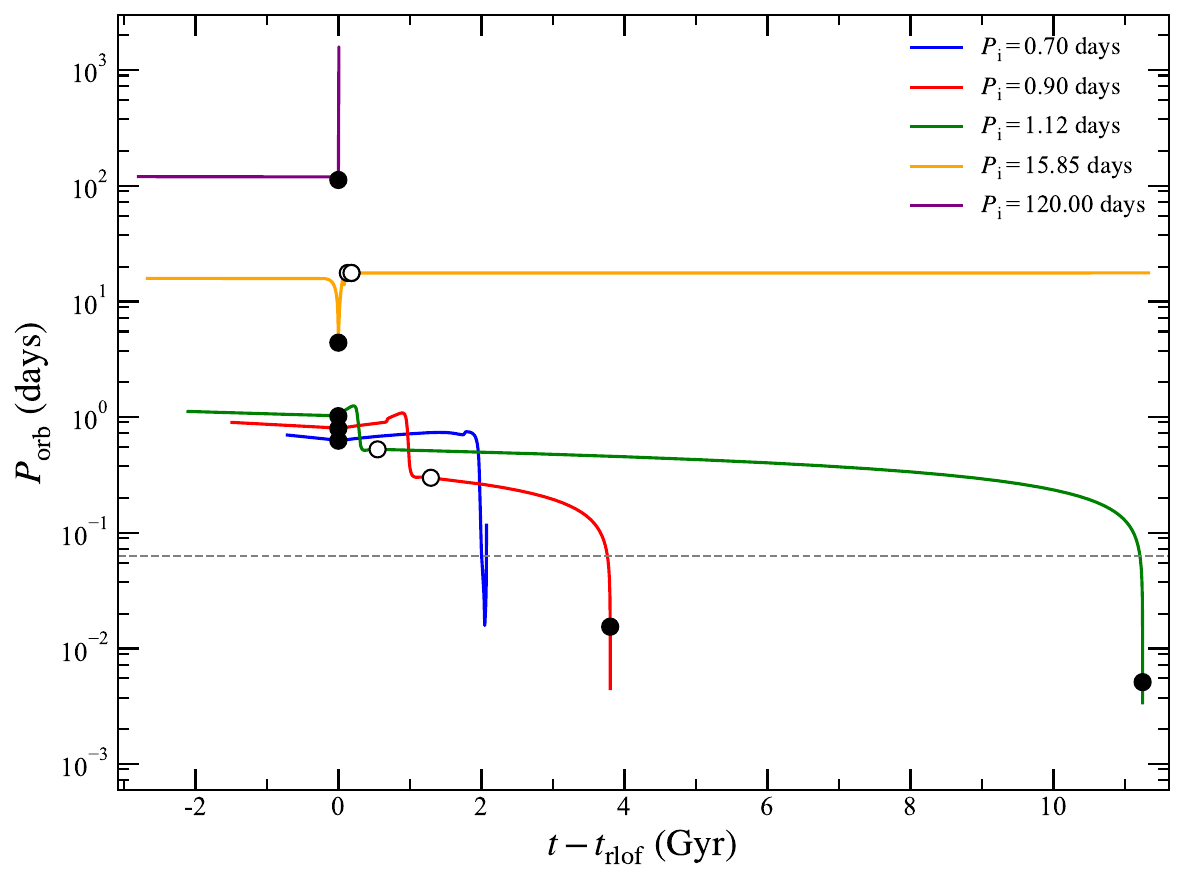}
\includegraphics[width=0.95\linewidth,trim={0 0 0 0},clip]{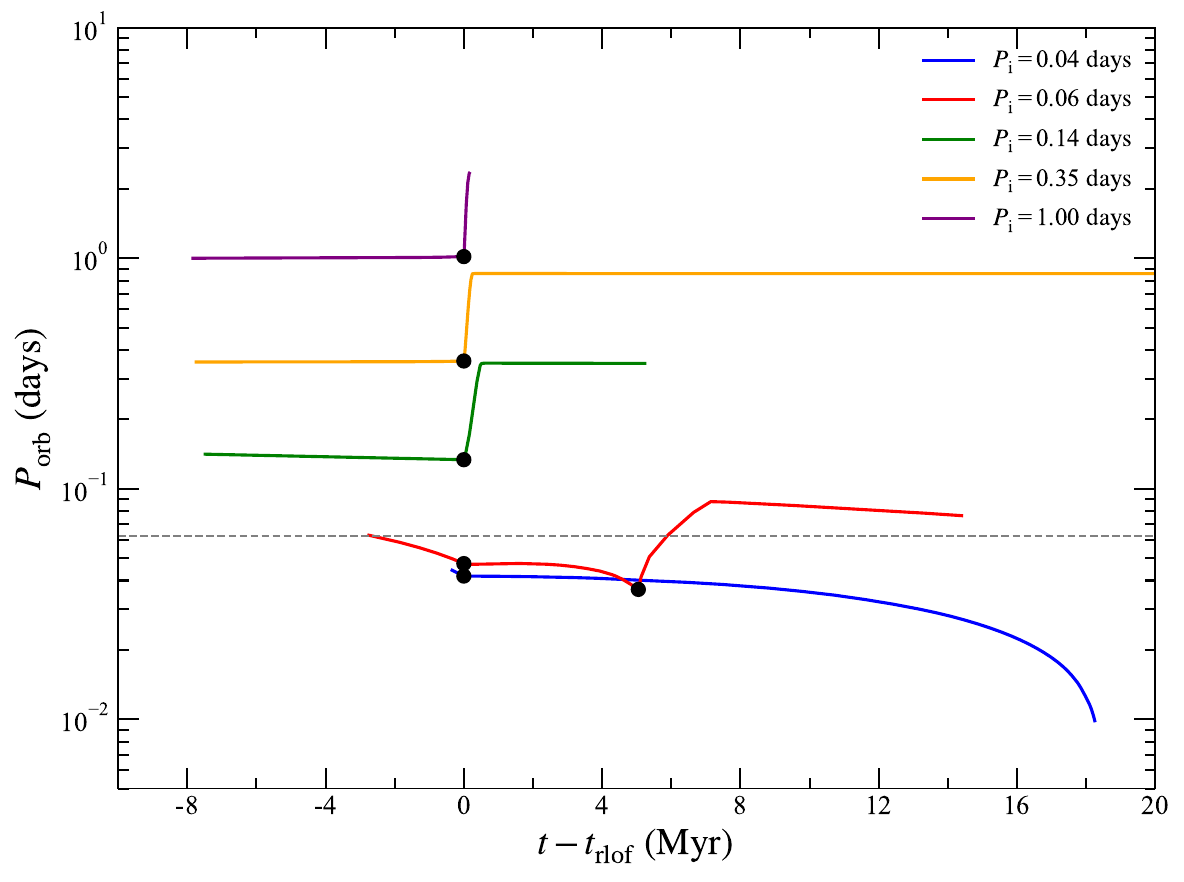}
\caption{Evolution of BH binaries with a $1.5~ M_\odot$ MS donor star (top panel) or a $1.3~ M_\odot$ naked He star (bottom panel) under different initial orbital periods in the orbital period vs. the time passed since the onset of mass transfer ($t-t_{\rm rlof}$) diagram. The initial mass of the BH is assumed to be $10~M_\odot$. The filled and open circles denote the onset and termination of mass transfer, respectively. The horizontal dashed line indicates the threshold period (90 minutes) of UCXBs.}  \label {fig:orbmass}
\end{figure}

\begin{figure}
\centering
\includegraphics[width=0.95\linewidth,trim={0 0 0 0},clip]{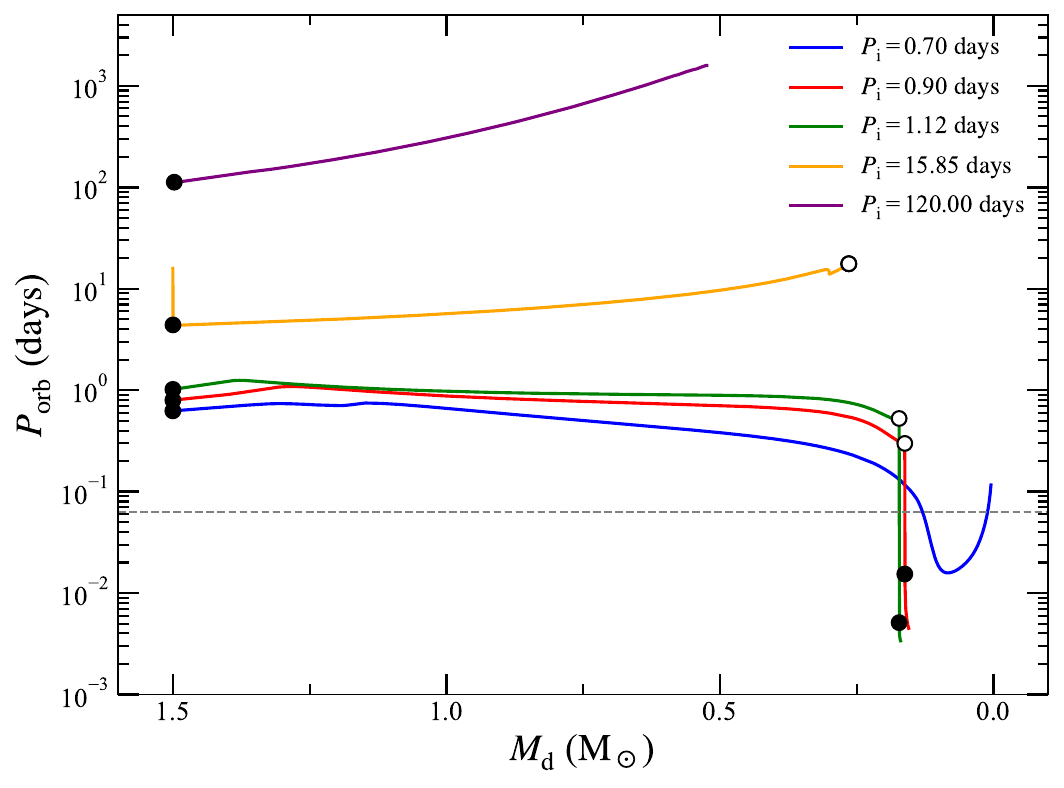}
\includegraphics[width=0.95\linewidth,trim={0 0 0 0},clip]{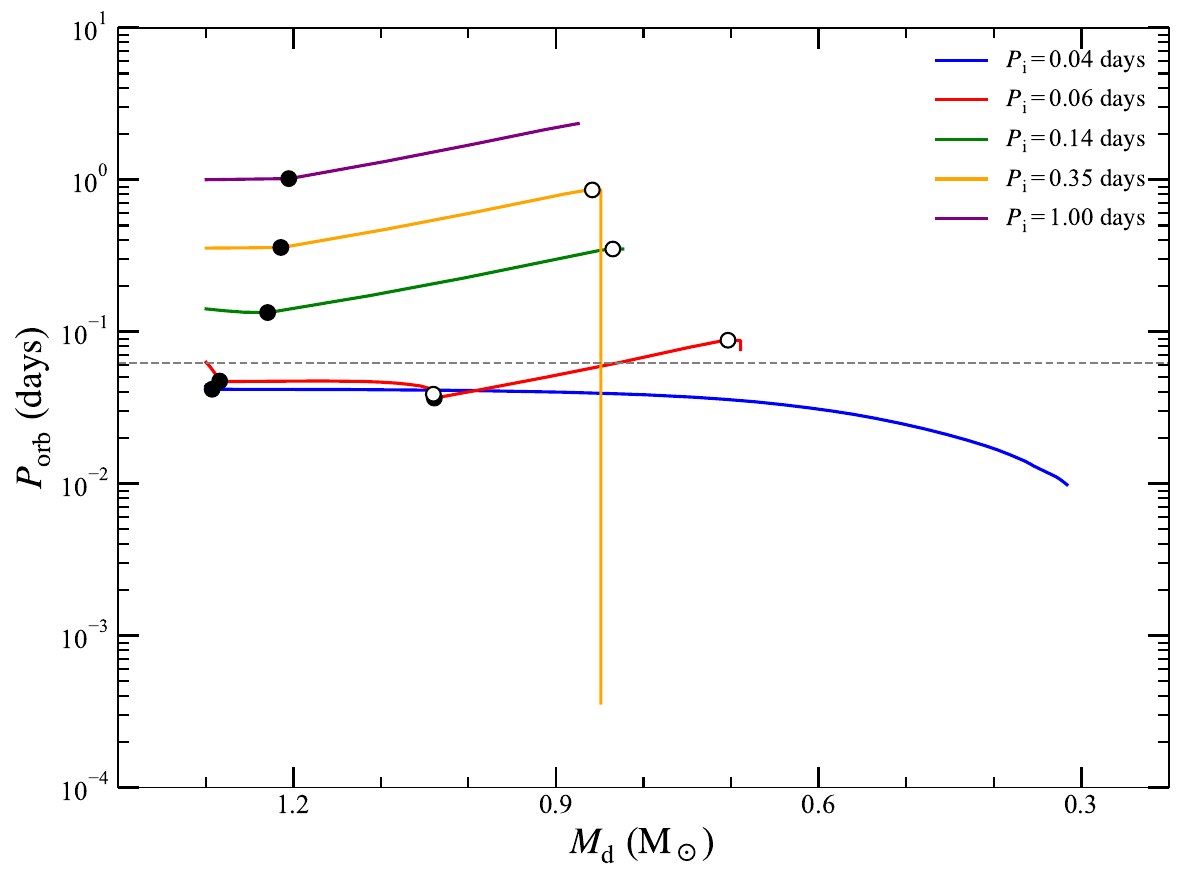}
\caption{Same as Figure 1, but for the evolution of BH binaries in the orbital period vs. donor-star masses diagram. The top and bottom panels correspond to evolutionary sequences of BH-MS binaries and BH-He star binaries, respectively. }  \label {fig:orbmass}
\end{figure}

Figure 3 displays the evolution of mass-transfer rates of our evolutionary examples. In two systems with $P_{\rm orb,i}=15.85$ and $120~\rm days$, donor stars have developed deep convective envelopes through long-term nuclear evolution, resulting in relatively high mass-transfer rates of $\sim 10^{-8}-10^{-7}~M_\odot\,\rm yr^{-1}$ in short timescales of $\sim0.01-0.1~\rm Gyr$. In three systems with narrow orbits, donor stars transfer mass onto accreting BHs at rates of $\sim 10^{-10}-10^{-9}~M_\odot\,\rm yr^{-1}$ in relatively long timescales of $\sim0.2-2~\rm Gyr$. After a massive pre-WD forms, the system with $P_{\rm orb,i}=15.85~\rm days$ experiences an extremely short mass-transfer episode at a rate of $\sim 10^{-6}~M_\odot\,\rm yr^{-1}$ due to a hydrogen shell flash (see also Figure 5). Two systems with $P_{\rm orb,i}=0.9$ and $1.12~\rm days$ first evolve into detached BH-WD systems, then GR drives the second mass transfer at high rates of $\sim 10^{-7}-10^{-6}~M_\odot\,\rm yr^{-1}$ in the UCXB stage.

In the He star channel, the system with $P_{\rm orb,i}=0.04~{\rm day}$ always proceeds the mass transfer at a rate of $\sim10^{-7}~M_\odot\,\rm yr^{-1}$ in a relatively long timescale of $\sim20~\rm Myr$. Because of a deep He envelope, three systems with long initial orbital periods of $0.14-1.0~\rm days$ initiate mass transfer that starts after He core burning ceases, but before  C core burning commences \citep[Case BB mass transfer,][]{dewi02}, at relatively high rates of $\sim10^{-6}~M_\odot\,\rm yr^{-1}$ in short timescales of $\sim0.2-0.6~\rm Myr$. After the He-rich envelope is exhausted, two systems with $P_{\rm orb,i}=0.14$ and $0.35~\rm days$ evolve toward detached BH-WD systems. The system with $P_{\rm orb,i}=0.06~{\rm day}$ first undergoes mass transfer that occurs during He core burning \citep[Case BA mass transfer,][]{dewi02}, at a relatively low rate of $\sim10^{-7}~M_\odot\,\rm yr^{-1}$ in a timescale of $\sim5~\rm Myr$. After a short-term detached episode, Case BB mass transfer proceeds at a relatively high rate of $\sim10^{-6}~M_\odot\,\rm yr^{-1}$ in a timescale of $\sim2~\rm Myr$, which is slightly shorter than that in the first mass-transfer stage. Compared with the MS channel, the mass transfer in the He star channel exhibits two features including high mass-transfer rate and short mass-transfer timescale.

\begin{figure}
\centering
\includegraphics[width=0.95\linewidth,trim={0 0 0 0},clip]{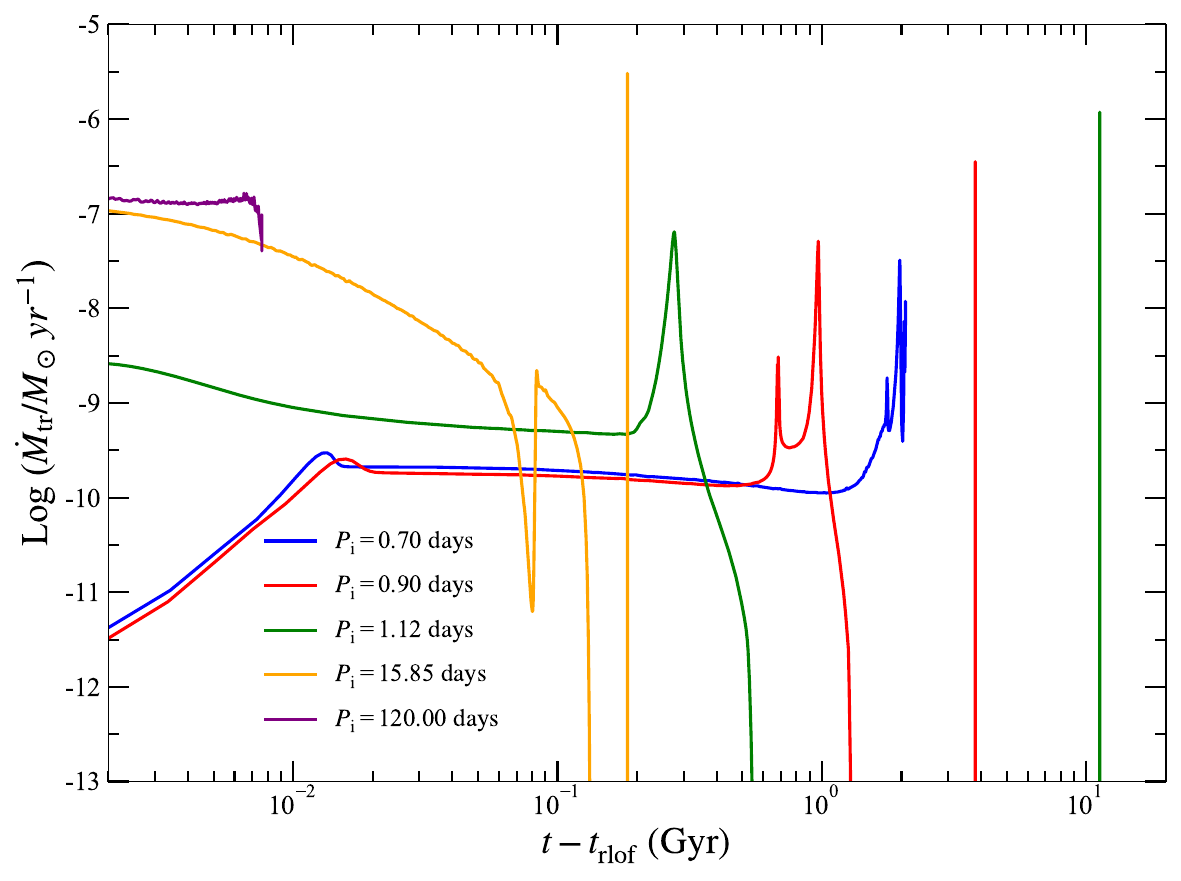}
\includegraphics[width=0.95\linewidth,trim={0 0 0 0},clip]{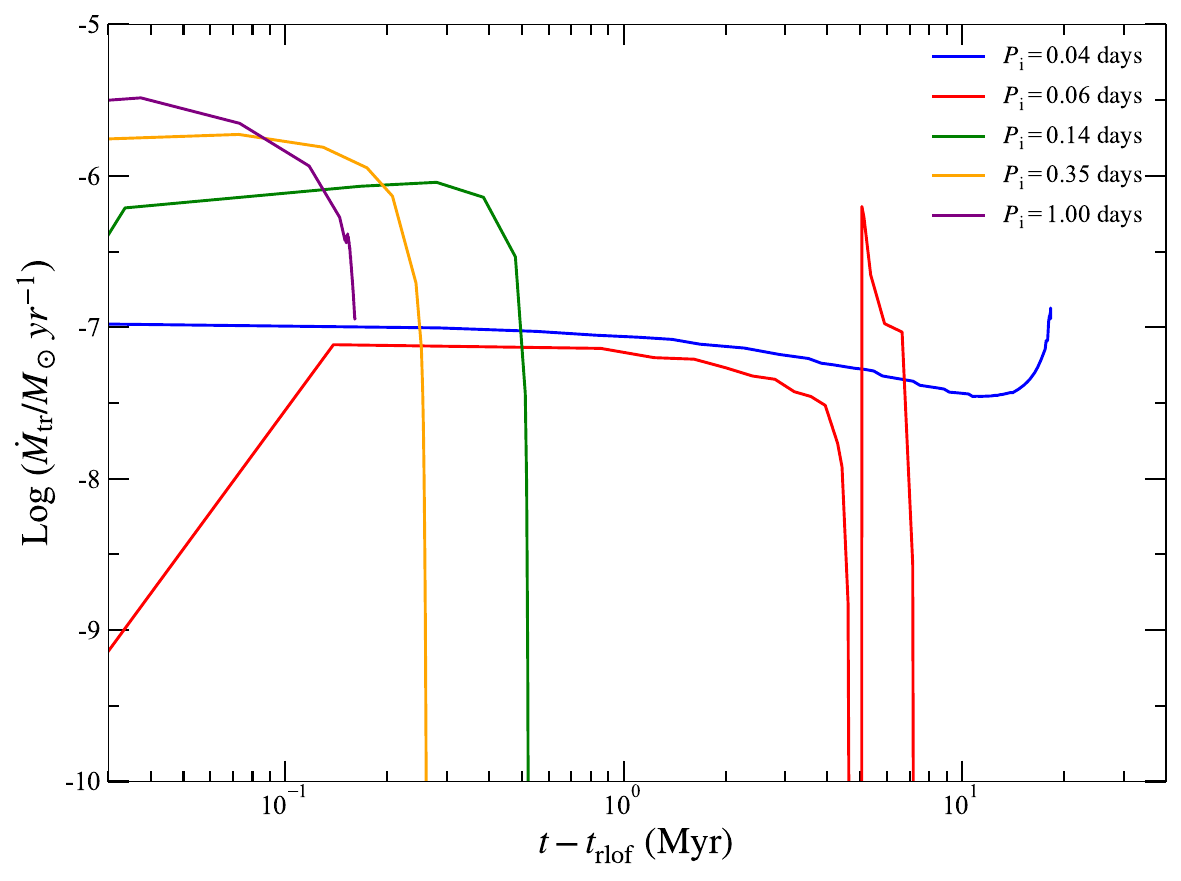}
\caption{Same as Figure 1, but for evolutionary tracks of BH binaries in the mass transfer rate vs. the time passed since the onset of mass transfer ($t-t_{\rm rlof}$) diagram. The upper and lower panels correspond to BH-MS binaries and BH-He star binaries, respectively.}  \label {fig:orbmass}
\end{figure}

\begin{figure}
\centering
\includegraphics[width=0.95\linewidth,trim={0 0 0 0},clip]{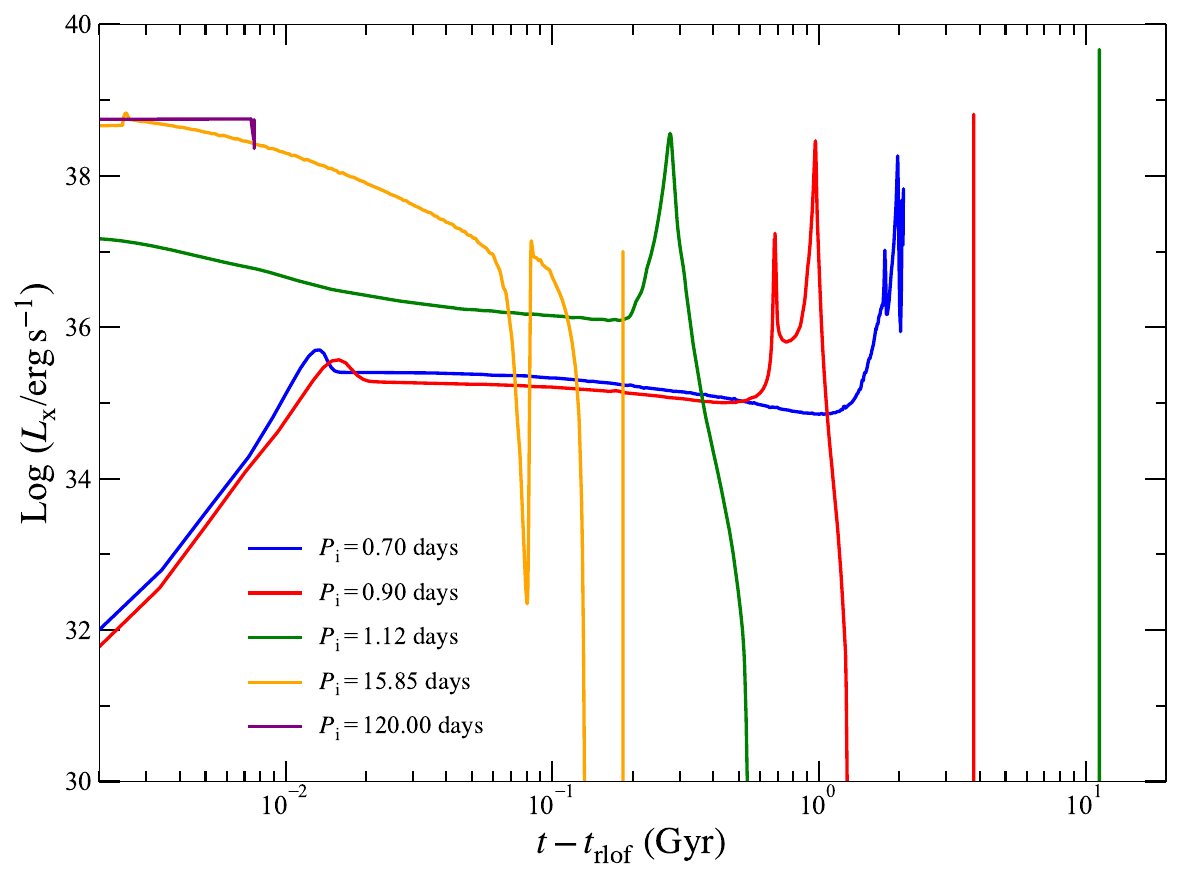}
\includegraphics[width=0.95\linewidth,trim={0 0 0 0},clip]{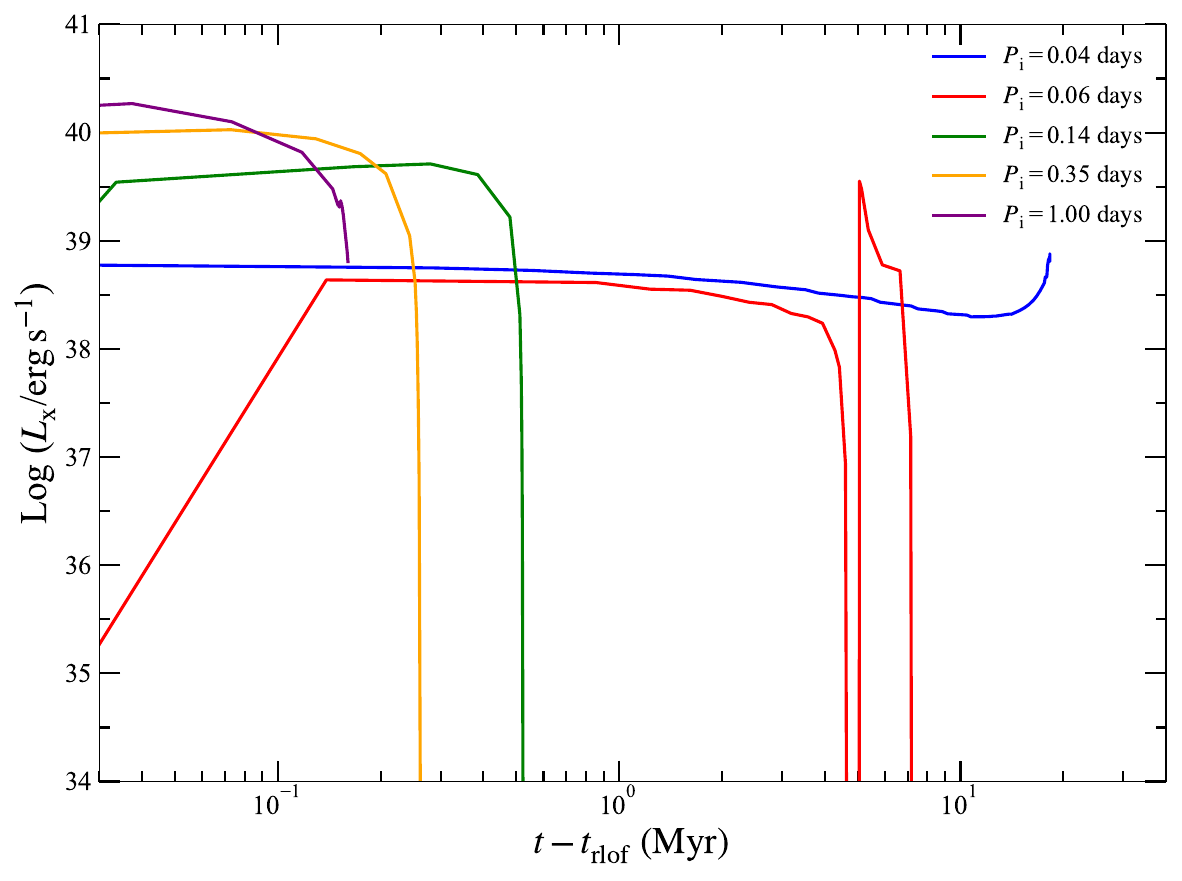}
\caption{Same as Figure 1, but for the evolution of X-ray luminosity of BH X-ray binaries. The top and bottom panels correspond to evolutionary tracks of BH X-ray binaries with MS and He star donor stars, respectively.}  \label {fig:orbmass}
\end{figure}

To study the detectability of BH X-ray binaries that are detectable by X-ray space telescopes, we calculate their X-ray luminosities using the following equation \citep{kord02}
\begin{equation}
L_{\rm X} =
\begin{cases}
~\epsilon \dot{M}_{\rm acc} c^2, & \dot{M}_{\rm crit} < \dot{M}_{\rm acc} \le \dot{M}_{\rm Edd} \\[6pt]
~\epsilon \left( \dfrac{\dot{M}_{\rm acc}}{\dot{M}_{\rm crit}} \right) \dot{M}_{\rm acc} c^2, & \dot{M}_{\rm acc} < \dot{M}_{\rm crit},
\end{cases}
\end{equation}
where $\epsilon$ = $0.1$ is the radiation efficiency of accretion disks surrounding BHs and $\dot{M}_{\rm crit}$ is the critical accretion rate, under which X-ray luminosity is proportional to $\dot{M}_{\rm acc}^2$ due to an optically thin, advection-dominated accretion flow \citep{nara95}. In the calculation, we take $\dot{M}_{\rm crit}=10^{-9}\,M_\odot\,{\rm yr}^{-1}$ for a stellar-mass BH of $10~M_\odot$ \citep{hopm04}.

Figure 4 illustrates the evolution of X-ray luminosities of our evolutionary examples. In the MS channel, BH X-ray binaries radiate X-ray luminosities in the range of $\sim10^{35}-10^{38}\,\rm erg\,s^{-1}$. Among five systems, only the system with $P_{\rm orb,i} = 1.12~\rm days$ has an X-ray luminosity of $>10^{39}~\rm erg\,s^{-1}$ and can appear as an ultraluminous X-ray source (ULX) in the UCXB stage. In the He star channel, three BH X-ray binaries with long initial orbital periods ($P_{\rm orb,i} = 0.14, 0.35$, and $1.0~ \rm days$) exhibit high X-ray luminosities of $\sim 10^{39}-10^{40}\,\rm erg\,s^{-1}$ and can be detectable as ULXs in relatively short timescales of $\sim 0.2-0.5~\rm Myr$. The system with $P_{\rm orb,i} = 0.04~\rm day$ cannot evolve into a ULX in its lifetime. However, the system with $P_{\rm orb,i} = 0.06~\rm day$ can appear as a ULX in the Case BB mass-transfer stage.

\begin{figure}
\centering
\includegraphics[width=0.95\linewidth,trim={0 0 0 0},clip]{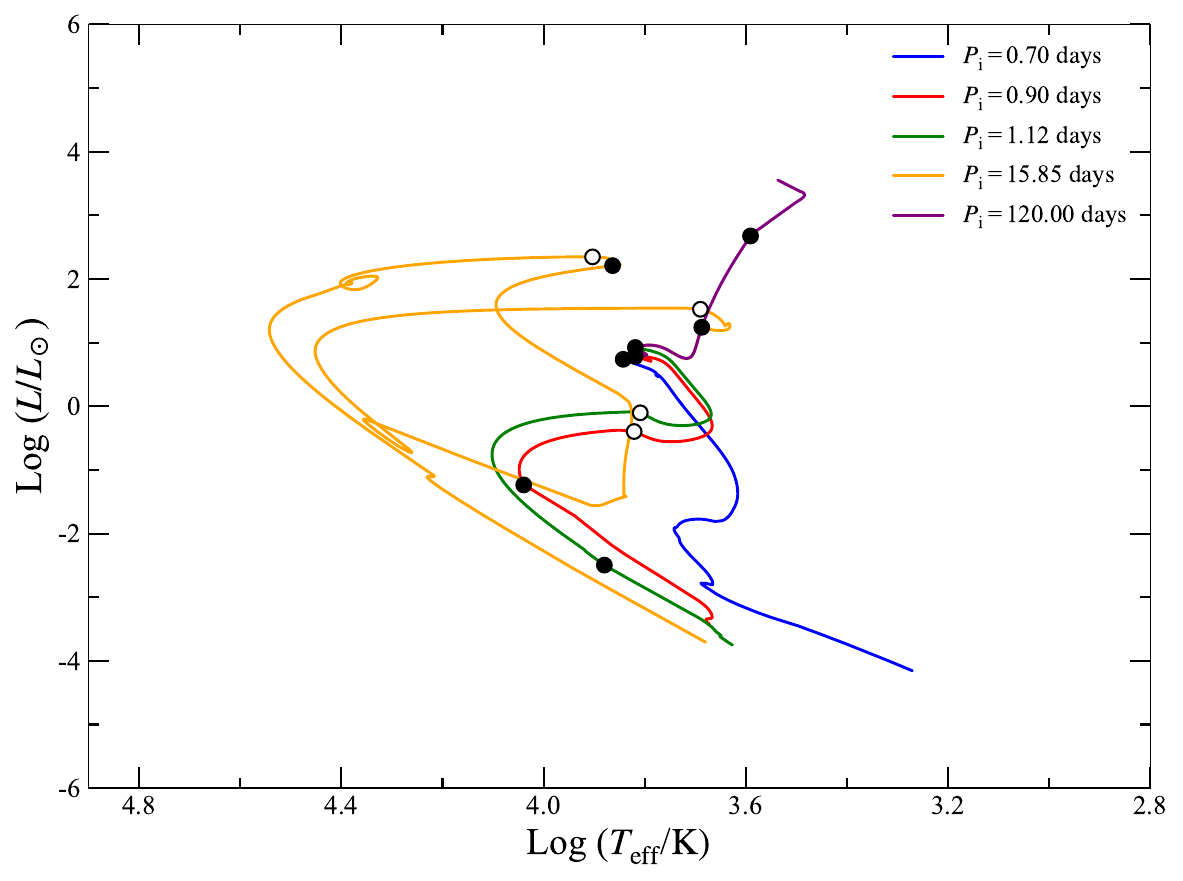}
\includegraphics[width=0.95\linewidth,trim={0 0 0 0},clip]{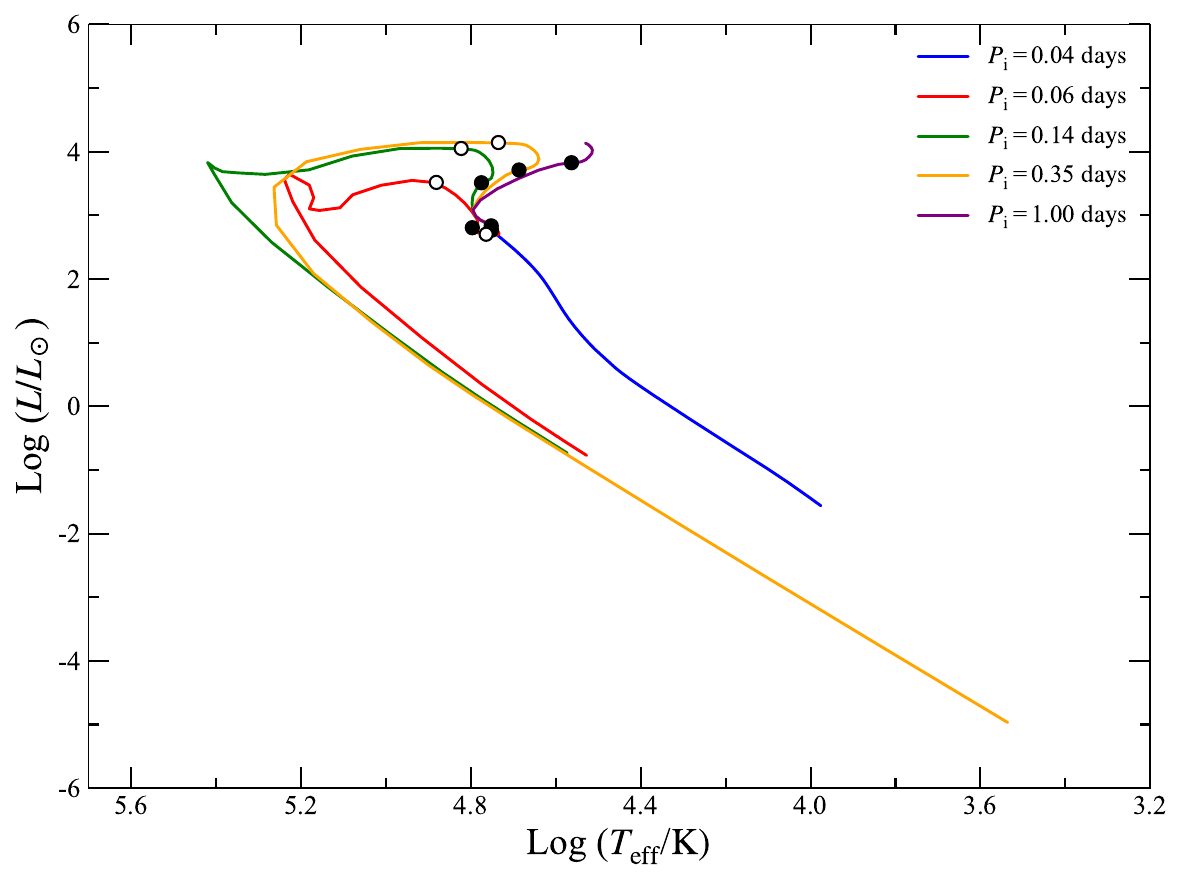}
\caption{Same as Figure 1, but for evolutionary tracks of donor stars in the H-R diagram. The top and bottom panels correspond to evolutionary sequences of BH-MS binaries and BH-He star binaries, respectively.}  \label {fig:orbmass}
\end{figure}

To understand the evolutionary properties of donor stars, in Figure 5 we depict the evolutionary tracks of donor stars in our evolutionary examples on the Hertzsprung–Russell (HR) diagram.  Among five BH-MS binaries, three donor stars with short initial orbital periods ($P_{\rm orb,i}=0.7, 0.9$, and 1.12 days) fill their Roche lobes in the MS stage, but the other two donor stars begin RLOF in the giant stage due to long initial orbital periods. Only one system with $P_{\rm orb,i}=15.85~\rm days$ undergoes a hydrogen shell flash on the surface of the He WD with a mass of $0.26~M_\odot$. In general, hydrogen shell flashes could be triggered in a range of proto-WD masses, which depends on the metallicity \citep{istr16} and whether or not element diffusion is included in the simulation \citep{alth01}. Our simulations show that the BH-MS binaries with $M_{\rm bh,i}=10~M_\odot$ and $M_{\rm d,i}=1.5~M_\odot$ experience hydrogen shell flashes (the peak luminosity is $\sim10^3~L_\odot$) when initial orbital periods are in the range of $6.0-20.2$ days. The masses of pre-WDs in the above systems are in the range of $0.215- 0.299~ M_\odot$. This mass range is in good agreement with the pre-WD mass range ($0.212-0.319~ M_\odot$) that can trigger hydrogen shell flashes in a basic model with $Z=0.02$ \citep{istr16}. In the hydrogen flash stage, the donor star experiences RLOF in an extremely short timescale. In the final stage, four donor stars except the one with $P_{\rm orb,i}=120~\rm days$ have luminosities of $\sim10^{-4}-0.1~L_\odot$ and effective temperatures of $\sim3000-10000~ \rm K$, implying that they have already evolved into WDs. In the He star channel, four donor stars with $P_{\rm orb,i}=0.04, 0.06, 0.14$, and 0.35 days already evolve into WDs, which have luminosities of $\sim10^{-5}-0.1~L_\odot$ and effective temperatures of $\sim4000 - 40000~ \rm K$. Compared with the MS channel, the WDs formed through the He star channel have high effective temperatures because of high masses. Meanwhile, WDs have not triggered shell flashes in three detached BH-WD systems.

\subsection{Initial parameter spaces of BH binaries}
To understand the progenitor properties of detached BH-WD binaries, we perform extensive numerical calculations for BH-MS and BH-He star systems. Figure 6 summarizes the initial parameter space of BH binaries that can evolve toward detached BH-WD systems in the initial orbital period versus initial donor-star mass diagram. During the evolution, BH binaries are thought to be detached systems if donor stars decouple from their Roche lobes. Meanwhile, donor stars are regarded as WDs when their surface gravity satisfies $\log (g/\rm cm\,s^{-1)}>6.3$ and effective temperatures are smaller than $80000~\rm K$ \citep[see also Figure 4 in][]{drou23}.

In the MS channel, those BH-MS binaries with $M_{\rm d,i}=1.0-5.0~ M_\odot$ and initial orbital periods of $\sim0.7-200~\rm days$ are potential progenitors of detached BH-WD systems. A more massive donor star can develop a more massive CO core in a shorter initial orbital period, resulting in the rapid change of central physical quantities of the CO core and achievement of a minimum time step limit in the detailed stellar evolution model. Therefore, the system with a more massive donor star tends to have an upper boundary with a shorter initial orbital period. In our calculations, BH–MS systems with $M_{\rm d,i}\ge5.5~M_\odot$ terminate their evolution due to the minimum timestep limit. According to stellar evolution theory, these systems with massive donor stars could eventually form detached BH–WD binaries. Similar to our evolutionary examples, some systems with short initial orbital periods of $0.4-4~\rm days$ ($0.7~\rm day$) always experience mass transfer and cannot evolve toward detached systems when $M_{\rm d,i}=1.0~M_\odot$ ($1.5~M_\odot$). However, these systems can appear as UCXBs in a Hubble time \citep[see also][]{qin23}.

Due to GR, the merger timescale of a detached BH-WD system is \citep{pete64}
\begin{equation}
\begin{aligned}
\tau_{\rm merge} \approx 13.7\ \mathrm{Gyr}
\left( \frac{P_{\rm orb}}{0.6~\rm day} \right)^{8/3}
\left( \frac{10~M_\odot}{M_{\rm bh}} \right)\\
\left( \frac{0.18~ M_\odot}{M_{\rm wd}} \right)
\left( \frac{M_{\rm bh}+M_{\rm wd}}{10.18 M_\odot} \right)^{1/3},
\end{aligned}
\end{equation}
where $M_{\rm wd}$ is the WD mass. If the merger timescale of detached BH-WD systems is shorter than a Hubble time, they could evolve toward some peculiar astrophysical sources or events such as UCXBs, TDEs, low-frequency GW sources, and long gamma-ray bursts. If the merger timescale of detached BH-WD systems is shorter than a Hubble time, these systems could give rise to peculiar astrophysical sources and events, such as UCXBs, TDEs, low-frequency GW sources, and long gamma-ray bursts. Therefore, we define those detached BH-WD systems with $\tau_{\rm merger}<14~\rm Gyr$ as compact systems. In the parameter space of the MS channel, two systems with $(M_{\rm d,i}, P_{\rm orb,i})=(1.0~M_\odot, 5.6~\rm days)$ and $(1.5~M_\odot, 1.0~\rm day)$ can eventually evolve into compact detached BH-WD systems. These two systems have initial orbital periods near the bifurcation periods.

It is worth emphasizing that those BH-MS binaries (marked with crosses) cannot evolve into detached BH-WD systems in the simulation due to the minimum timestep limit. In theory, those BH-MS systems could form detached BH–WD binaries with relatively long orbital periods, which cannot merge in a Hubble time. Therefore, it is impossible to form compact detached BH-WD systems for those BH-MS binaries marked with crosses.

In the He star channel, detached BH-WD systems' progenitors are BH-He star binaries with initial He-star masses of $0.32-2.3~ M_\odot$ and initial orbital periods in the range of $\sim0.04-10~\rm days$. The upper boundary of orbital periods tends to move down when He-stars' masses increase. This is because a more massive He star could develop a more massive CO core in a shorter evolutionary timescale (corresponds to a shorter initial orbital period), leading to the rapid change of central physical quantities of the WD and achievement of a minimum time step limit in the simulation. It is worth emphasizing that those BH-He star systems with $M_{\rm d,i}=0.32-0.9~M_\odot$ and initial orbital periods longer than $10~\rm days$ could also evolve into detached BH-WD systems. The He stars in some systems with long initial orbital periods cannot fill their Roche lobes and evolve into WDs without binary interaction. When $M_{\rm d,i}=0.32-1.3~M_\odot$ and $P_{\rm orb,i}=0.02-0.2~\rm days$, some systems always proceed mass transfer and cannot evolve into detached systems. Due to the minimum timestep limit, the evolution of BH-He star systems with massive He stars of $\ge2.4~M_\odot$ terminates before they evolve into detached BH-WD systems.

Similar to the MS channel, some BH-He star binaries (marked with crosses) cannot evolve into detached BH-WD system in the MESA simulation due to the minimum time step limit. Because these systems have high He-star masses or long initial orbital periods, they will develop massive CO cores and reach relatively high O abundance in the core or surface during the evolution. Subsequently, a rapid change of central (or surface) physical quantities gives rise to the achievement of the minimum time step limit. In principle, these BH-He star binaries could evolve into detached BH-WD systems. However, only systems whose progenitors have relatively short initial orbital periods can merge in a Hubble time. According to the two component's masses and orbital period when the code stops, those BH-He star binaries located on the curve in the lower panel of Figure 6 can also merge in a Hubble time.

In the initial parameter space that can produce detached BH-WD systems, about 50\% of BH-He star systems can eventually evolve into compact systems. The BH-WD systems whose progenitors have short initial orbital periods ($\sim0.04-0.7~\rm days$) and massive He stars ($0.7-2.3~ M_\odot$) can merge in a Hubble time. Compared with the MS channel, the He star channel is more conducive to produce compact detached BH-WD systems because of the semi-degenerate structure of He stars.

\begin{figure}
\centering
\includegraphics[width=0.95\linewidth,trim={0 0 0 0},clip]{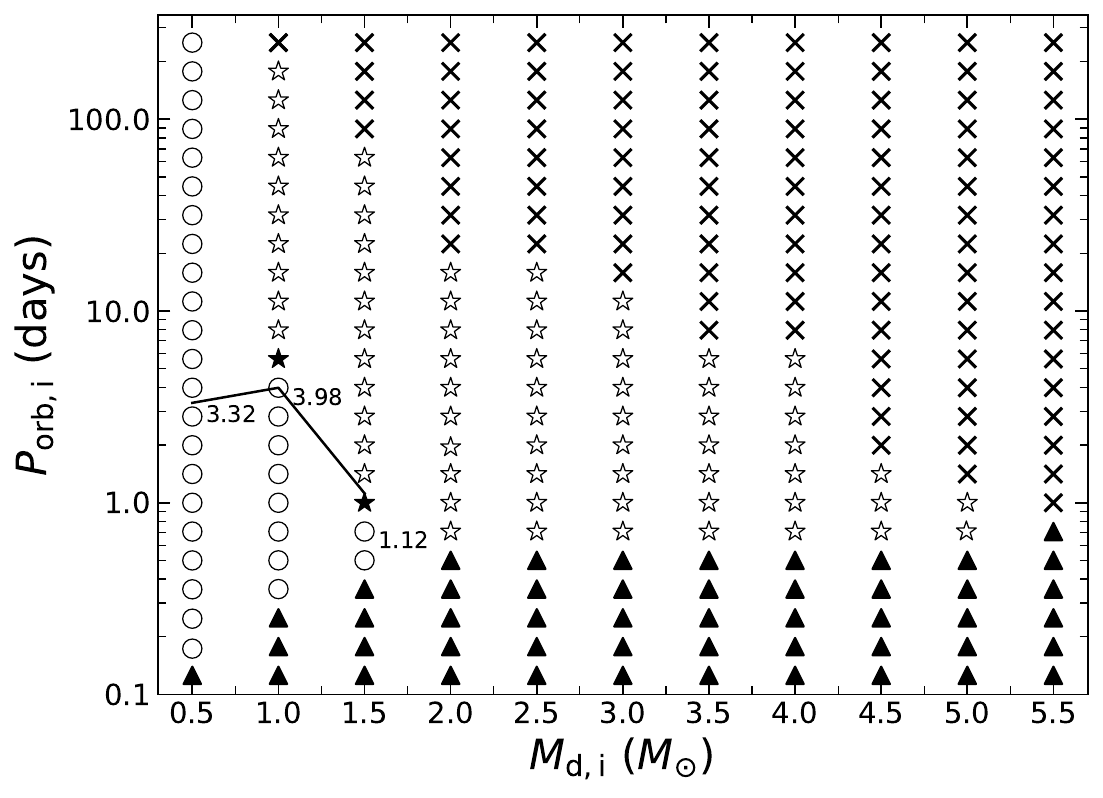}
\includegraphics[width=0.95\linewidth,trim={0 0 0 0},clip]{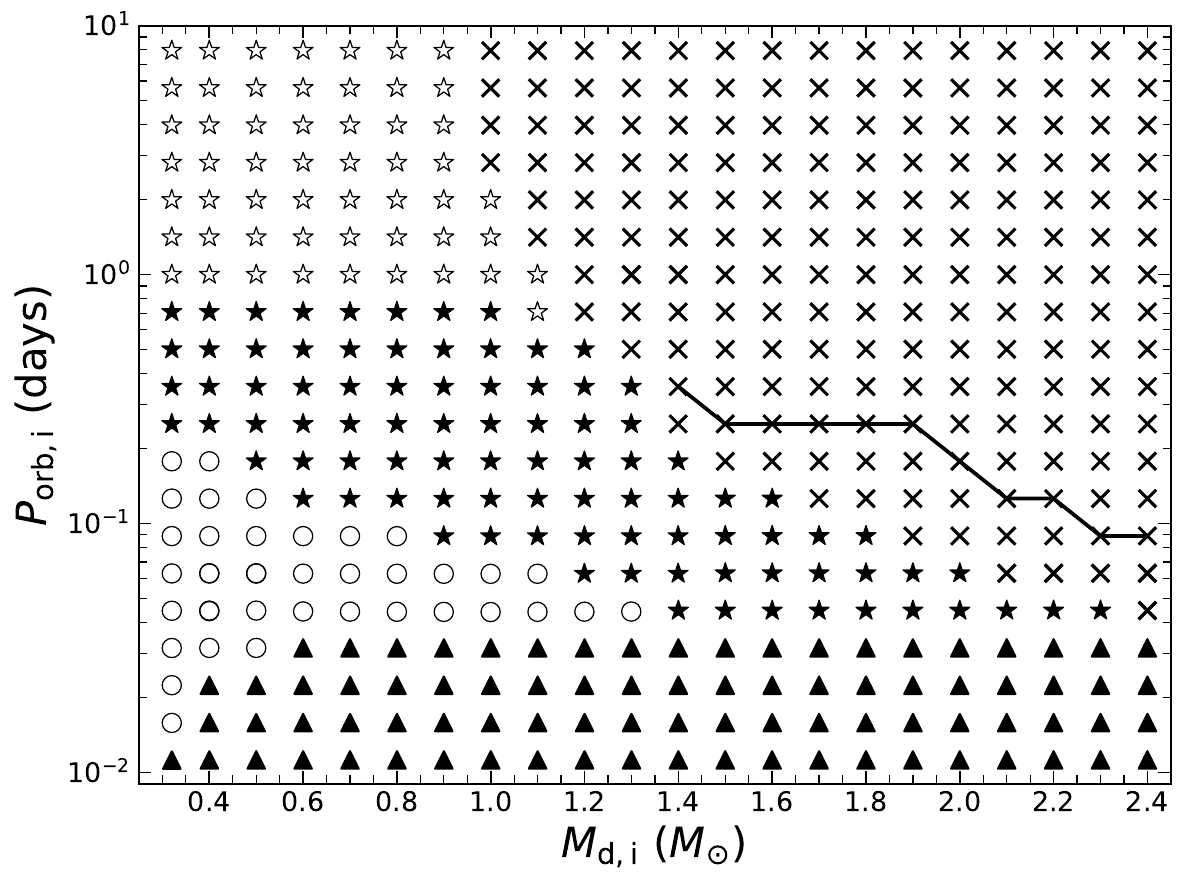}
\caption{Parameter space distribution of BH-MS binaries (top panel) and BH-He star binaries (bottom panel) that can evolve toward detached BH-WD systems in the initial orbital period versus donor-star mass diagram. In the calculations, we adopt a constant initial BH mass of $10~ M_\odot$. The filled and open stars represent BH binaries which can eventually evolve into compact and noncompact detached BH-WD systems, respectively. Open circles stand for BH binaries whose mass transfer always proceeds. Crosses denote those systems whose evolution terminates because of the minimum timestep limit. The filled triangles correspond to BH binaries whose donor stars have already filled their Roche lobe at the beginning of binary evolution. In the top panel, numbers inside the solid curve are the bifurcation periods of BH-MS binaries with different donor-star masses. In the bottom panel, those BH-He star binaries located on the solid curve can merge in a Hubble time according to two component's masses and orbital period when the code stops.}  \label {fig:orbmass}
\end{figure}

\subsection{Parameter space of nascent detached BH-WD systems}
Figure 7 presents the parameter space of nascent detached BH-WD binaries formed through MS and He star channels. In the MS channel, the WDs' masses and orbital periods of nascent detached BH-WD systems are $0.15-0.68~M_{\odot}$ and $8-4\times10^{4}~\rm hours$, respectively. There only exist two compact detached BH-WD systems, which have WD masses of $0.15-0.17~M_\odot$ and short orbital periods of 10 hours. Those WDs with masses smaller than $0.45~M_\odot$ should be He WDs, thus there exists a tight correlation between WDs' masses and orbital periods. This correlation is very similar to the one which is already notoiced in binary millisecond pulsars \citep{savo87,rapp95,taur99}.

Because BH-He star systems are post-common envelope binaries, they have extremely compact orbits. Most BH-He star systems already evolve into BH-WD binaries before the RLOF. As a consequence, there is significant ‌overlap between the parameter space of nascent detached BH-WD systems and the one of their progenitors (see also Figure 6). In the He star channel, nascent BH-WD systems possess WDs' masses in the range of $0.32-0.95\, M_\odot$ and orbital-periods range of $\sim 1-2.0\times10^{3}~\rm hours$. Our simulation indicate that the isolated binary evolution channel cannot produce detached BH-WD systems with WDs' masses higher than $1.0~M_\odot$. As the evolutionary products of post-common envelope binaries, there is no correlation between He WD mass and orbital period in the He star channel \citep{yama24}. Compared with the MS channel, the He star channel produces a large number of compact detached BH-WD systems (with orbital periods $\le 0.2~\rm day$), which possess massive WDs and relatively narrow orbits. 

\begin{figure}
\centering
\includegraphics[width=0.95\linewidth,trim={0 0 0 0},clip]{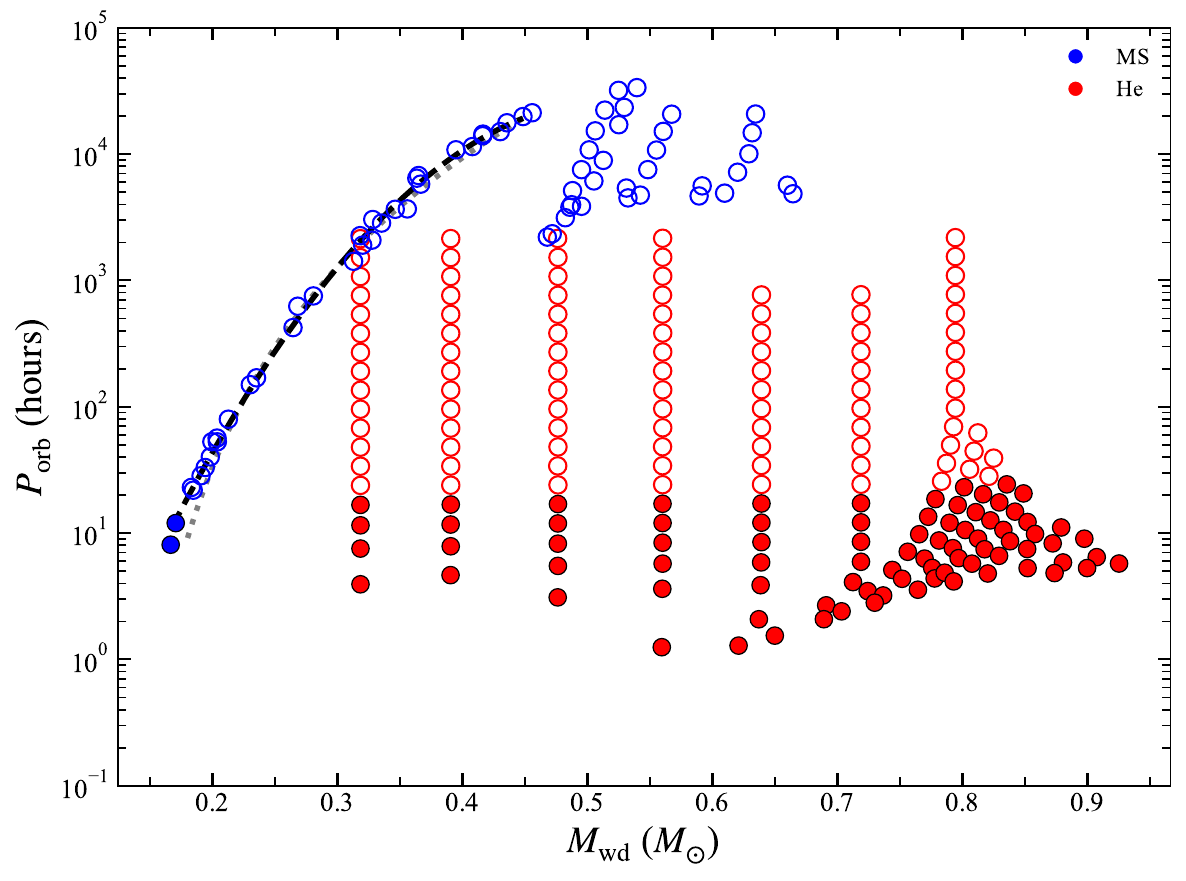}
\caption{Parameter space distribution of nascent detached BH-WD binaries in the orbital period vs. WD mass diagram. The blue and red circles represent those systems formed through the MS channel and He star channel, respectively. The filled and open circles correspond to the compact and noncompact detached BH-WD systems. The dashed and dotted curves describe the relation between orbital period and He WD mass obtained by this work and \cite{taur99}.}
\end{figure}

\section{Discussion} 
\label{sec4}
\subsection{Detectability of detached BH-WD systems as low-frequency GW sources}
After the formation of detached BH-WD systems, GR will drive their orbits to continuously shrink. Due to relatively high chirp masses, low-frequency GW signals emitting from compact detached BH-WD binaries can be detected by future space-based GW detectors. Assuming a four-year mission duration, the characteristic strain of GW signals emitting by a binary can be estimated as \citep{chen20}
\begin{equation}
h_{\rm c}\approx3.75\times10^{-20}\left(\frac{f_{\rm gw}}{1~\rm mHz}\right)^{7/6}\left(\frac{\mathcal{M}}{1~M_\odot}\right)^{5/3}\left(\frac{10~\rm kpc}{d}\right),
\end{equation}
where $f_{\rm gw}=2/P_{\rm orb}$ is the GW frequency, $d$ is the distance of the GW source, and the chirp mass is given by
\begin{equation} 
\mathcal{M}=\frac{(M_{\rm bh}M_{\rm wd})^{3/5}}{(M_{\rm bh}+M_{\rm wd})^{1/5}}.
\end{equation}
In the simulation, we take a constant distance of $d=10~\rm kpc$ for all BH-WD systems. The signal-to-noise ratio (SNR) of a quasi-monochromatic source can be estimated as \citep{robs19}
\begin{equation}
{\rm SNR} \approx \frac{h_{\rm c}(f)}{\sqrt{S_{\rm n}(f)f}},
\end{equation}
where $S_{\rm n}(f)$ is LISA’s strain spectral density. In this work, a sensitivity curve of LISA originating from an analytic estimation is adopted \citep[see also][]{robs19}.

\begin{figure}
\centering
\includegraphics[width=0.95\linewidth,trim={0 0 0 0},clip]{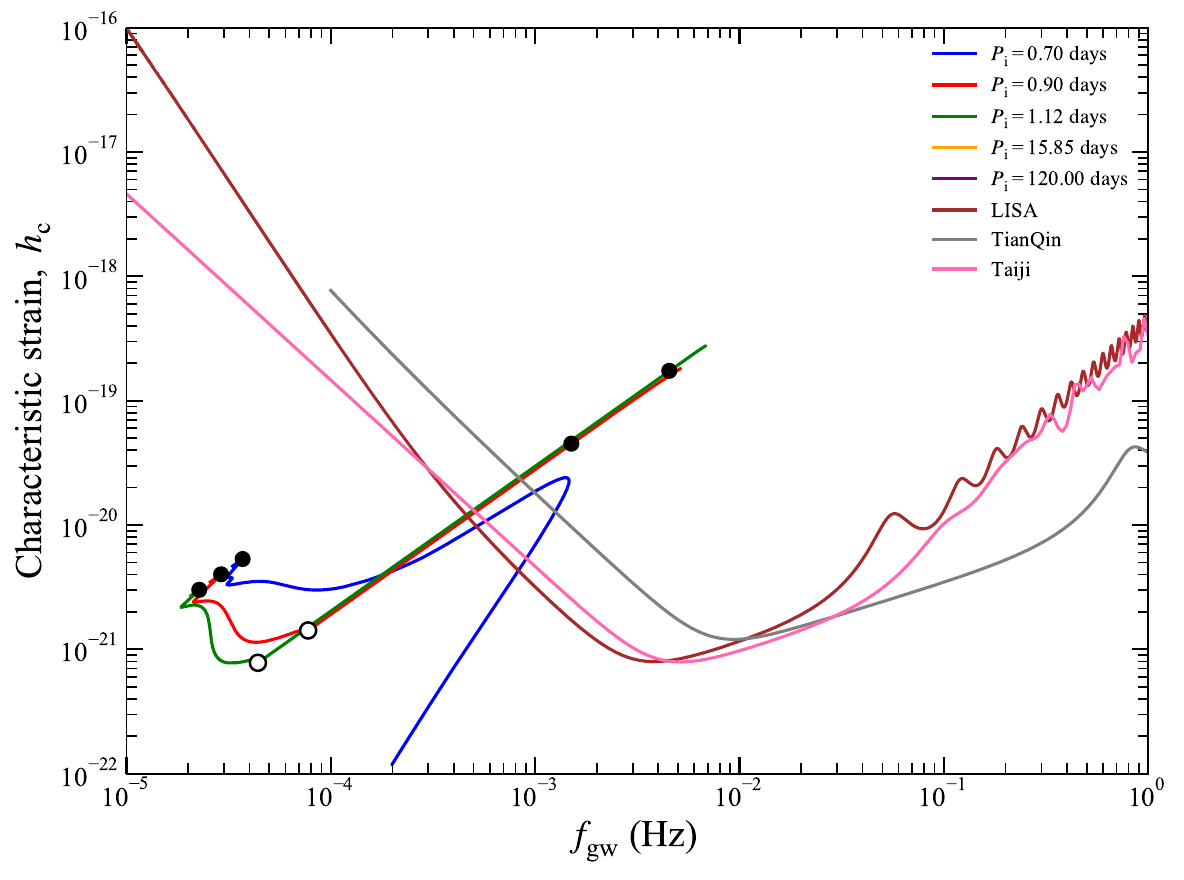}
\includegraphics[width=0.95\linewidth,trim={0 0 0 0},clip]{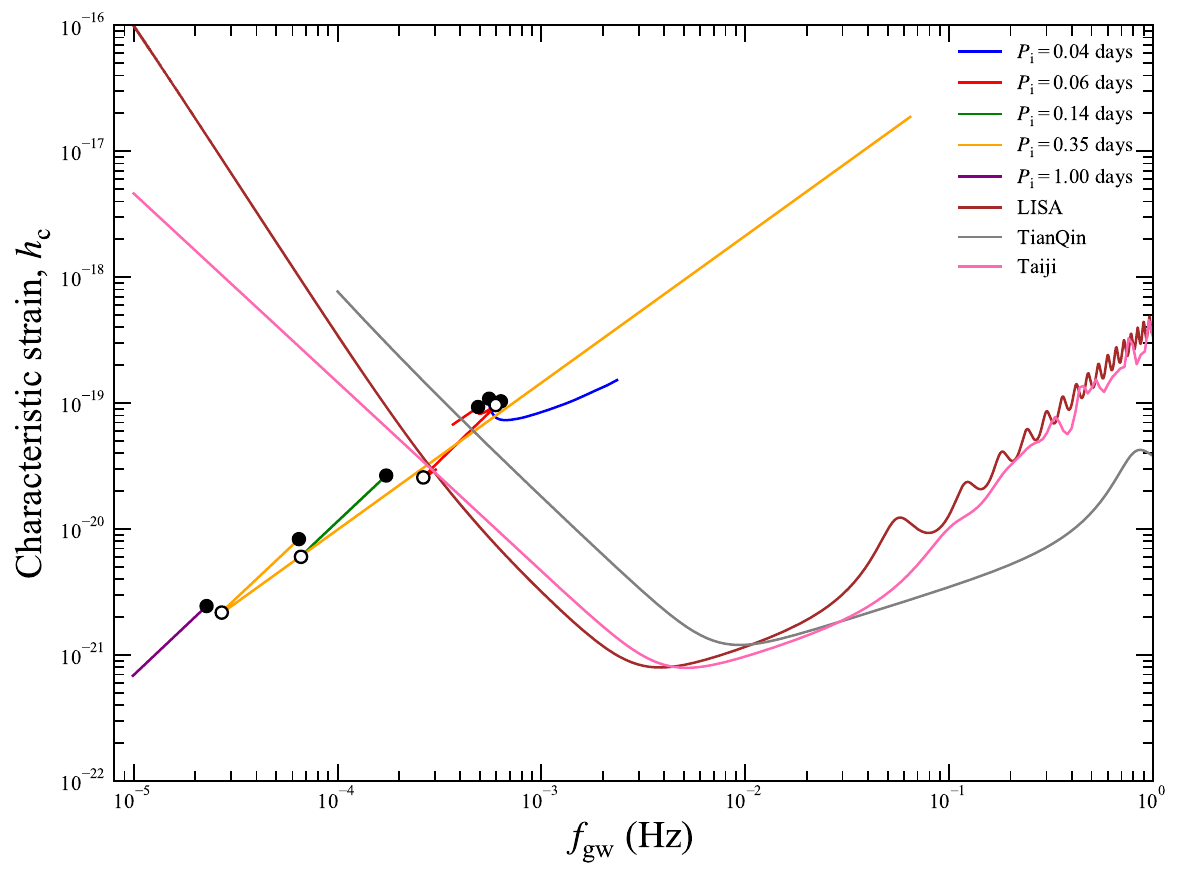}
\caption{Evolutionary tracks of our evolutionary examples in the characteristic strain vs. GW frequency diagram. The top and bottom panels corresponds to evolutionary sequences of BH-MS binaries and BH-He star binaries, respectively. The distances of all systems are assumed to be $10\,\rm kpc$. The filled and open circles mark the onset and termination of mass transfer, respectively.  The red, green, and pink curves are the sensitivity curves of LISA \citep{robs19}, TianQin \citep{wang19}, and Taiji \citep{ruan20} derived from numerical calculations for a 4 year mission duration, respectively.} 
\label {fig:orbmass}
\end{figure}

In Figure 8, we present the evolutionary tracks of our evolutionary examples in the characteristic strain versus GW frequency diagram. In the MS channel, two BH-MS binaries with $P_{\rm orb,i}=0.90$ and $1.12~\rm days$ can first evolve into detached BH-WD systems, which are potential low-frequency GW sources. These two systems have maximum SNRs of $11.2$ and $209.2$ for LISA prior to the second mass transfer, after which they appear as UCXBs. During the detached stage, the evolutionary tracks of two systems show the same slope as $\Delta(\log h_{\rm c})/\Delta(\log f_{\rm gw})=7/6$, which arises from the correlation of $h_{\rm c}\propto f_{\rm gw}^{7/6}$ for a constant chirp mass (see also equation 6). The system with $P_{\rm orb,i}=0.7~ \rm days $ always proceeds mass transfer and eventually evolves into an UCXB, which has a maximum SNR of $5.4$ at the shortest orbital period.

In the He star channel, the nascent BH+He star system with $P_{\rm orb,i} = 0.04$ and $0.06~\rm days$ can be instantly detected by LISA and Taiji at a distance of 10 kpc because of short orbital periods. BH-He star binaries with $P_{\rm orb,i}=0.06$, $0.14$, and $0.35~{\rm days}$ eventually evolve into detached BH-WD binaries, but two systems with $P_{\rm orb,i}=0.06$ and $0.14~\rm days$ cannot evolve into low-frequency GW sources due to the minimum timestep limit. The BH-WD binary evolved from the system with $P_{\rm orb,i}=0.35~\rm day$ can produce low-frequency GW signals detected by LISA with the highest SNR of $2596.9$. The system with $P_{\rm orb,i}=0.04~\rm day$ always appears as a UCXB, which is detectable by LISA with the highest SNR of $119.6$.  In principle, LISA is expected to detect low-frequency GW sources with ${\rm SNR}>7.5$ \citep{tint06}. Therefore, some compact detached BH-WD binaries formed through the isolated binary evolution channel are ideal LISA sources.

\subsection{Constraining BH mass in detached BH-WD systems with short orbital periods}
Our detailed binary evolution models indicate that, BH-MS binaries with $P_{\rm orb,i}=0.9-1.12~\rm days$ can evolve into detached BH-WD systems with a narrow WD-mass range of $M_{\rm wd}=0.15-0.17~M_\odot$ and orbital periods shorter than $0.5~\rm day$. Meanwhile, those BH-WD binaries can be detectable by space-borne GW detectors. The frequency derivative of GW signals emitting from a detached system is give by
\begin{equation}
\label{eq1}
\dot{f}_{\rm gw} =\frac{192(2\pi)^{8/3}}{5} \left( \frac{G \mathcal{M}}{c^3P_{\rm orb}^{11/5}} \right)^{5/3}.
\end{equation}
For a detached BH-WD system with $M_{\rm bh}=10~M_\odot$,  $M_{\rm wd}=0.16~M_\odot$, and $P_{\rm orb,i}=2000~\rm s$ (which corresponds to a GW frequency of 1 mHz), we can derive $\dot{f}_{\rm gw}=4\times10^{-18}~\rm Hz\,s^{-1}$. This frequency derivative is higher than the lower limit of $\dot{f}_{\rm gw,min}=2.5\times10^{-18}~\rm Hz\,s^{-1}$ that LISA can detect for a 4 year mission duration and a GW source with $\rm SNR=100$ \citep{taur18}. Therefore, it is possible to accurately determine the chirp masses of some detached BH-WD systems with high SNR.
Figure 9 describes the relation between chirp mass and BH mass for compact detached BH-WD systems evolved from the MS channel. When the chirp mass is $0.83~M_\odot$ ($1.10~M_\odot$), the BH mass can be constrained to be $M_{\rm bh}\approx10\pm0.9~M_\odot$ ($\approx20\pm1.8~M_\odot$), in which the BH mass is accurately determined within $10\%$. This error is slightly higher than that ($4\%$) in the determination of NS masses using a similar method \citep{taur18}. Therefore, compact detached BH-WD systems evolved from the MS channel provide an opportunity to constrain BHs' mass by the detection of low-frequency GW signals.

\begin{figure}
\centering
\includegraphics[width=0.95\linewidth,trim={0 0 0 0},clip]{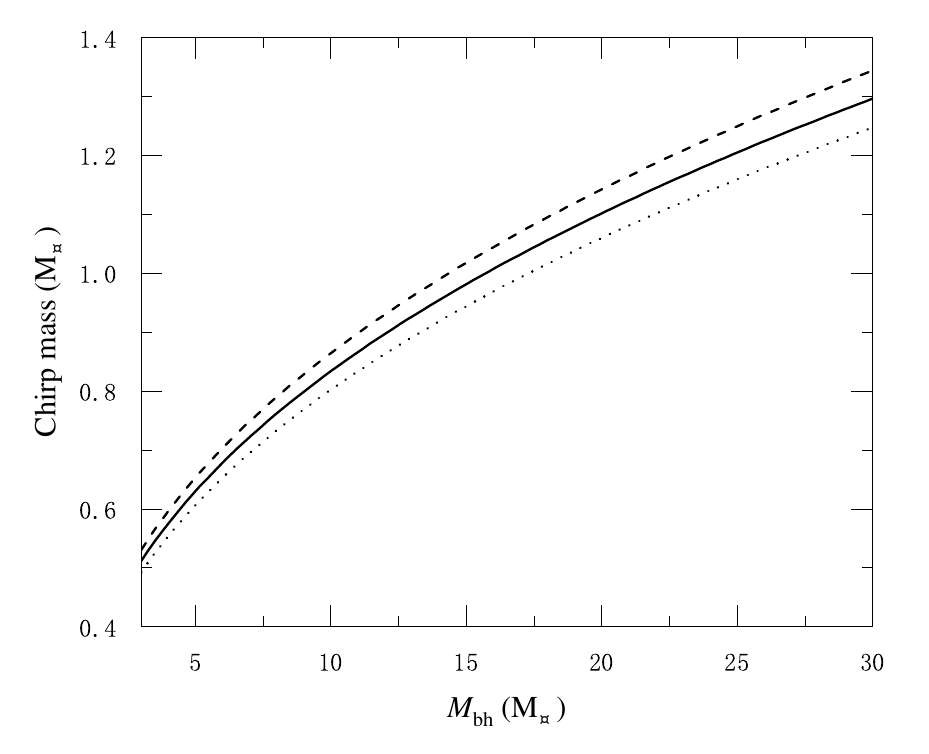}
\caption{Relation between chirp mass and BH mass for compact detached BH-WD systems evolved from the MS channel. The solid, dashed, and dotted curves represent the relation when the He-WD masses are $M_{\rm wd}=0.16, 0.17$, and $0.15~M_{\odot}$, respectively.} \label{fig:orbmass}
\end{figure}

\subsection{TDEs arising from detached BH-WD systems}
During the evolution of detached BH-WD binaries, a WD could be tidally disrupted by a BH if the orbital separation is smaller than the tidal disruption radius, thereby producing a TDE \citep{hill75,rees88}. Using a semi-analytical approach, \cite{zhan26} investigated the formation of TDEs evolving from stellar-mass BH-WD systems through the isolated binary evolution channel. For an initial BH mass of $10~M_{\odot}$, those BH-WD systems with an initial orbital-period range of $\sim5-31~\rm hours$ and an initial WD mass range of $0.15-1.4~M_{\odot}$ can potentially evolve toward TDEs.

It is an intriguing problem whether the isolated binary evolution can produce detached BH-WD systems that can trigger TDEs. Our detailed binary evolution model can produce detached BH-WD systems with $M_{\rm wd}=0.15-0.2~M_\odot$ and $P_{\rm orb}=8-31~\rm hours$ ($M_{\rm wd}=0.32-0.95~M_\odot$ and $P_{\rm orb}=1-31~\rm hours$) in the MS channel (the He star channel). According to the parameter space predicted by \cite{zhan26}, detached BH-WD systems with $M_{\rm wd}=0.15-0.2~M_\odot$ and $P_{\rm orb}\le15~\rm hours$ ($M_{\rm wd}=0.32-0.95~M_\odot$ and $P_{\rm orb}\le27~\rm hours$) formed through the MS channel (the He star channel) can potentially evolve toward TDEs in a Hubble time. Therefore, the isolated binary evolution channel can provide a substantial contribution to TDEs originating from BH-WD systems. However, we cannot produce detached BH-WD systems with short orbital periods $<30~\rm hours$ and massive WDs ($>0.95~M_\odot$) through the detailed binary evolution model due to the minimum time step limit. Furthermore, dynamic processes in dense clusters could also be responsible for the formation of BH-WD systems which cannot be formed in the isolated binary evolution channel. Employing 148 N-body simulations from the CMC Cluster Catalog, \cite{yang26} found that exchange encounters tends to produce BH-WD systems with massive WDs ($>0.8~M_\odot$). 

\begin{figure*}[t]
\centering

\includegraphics[width=0.48\textwidth,trim={0 0 0 0},clip]{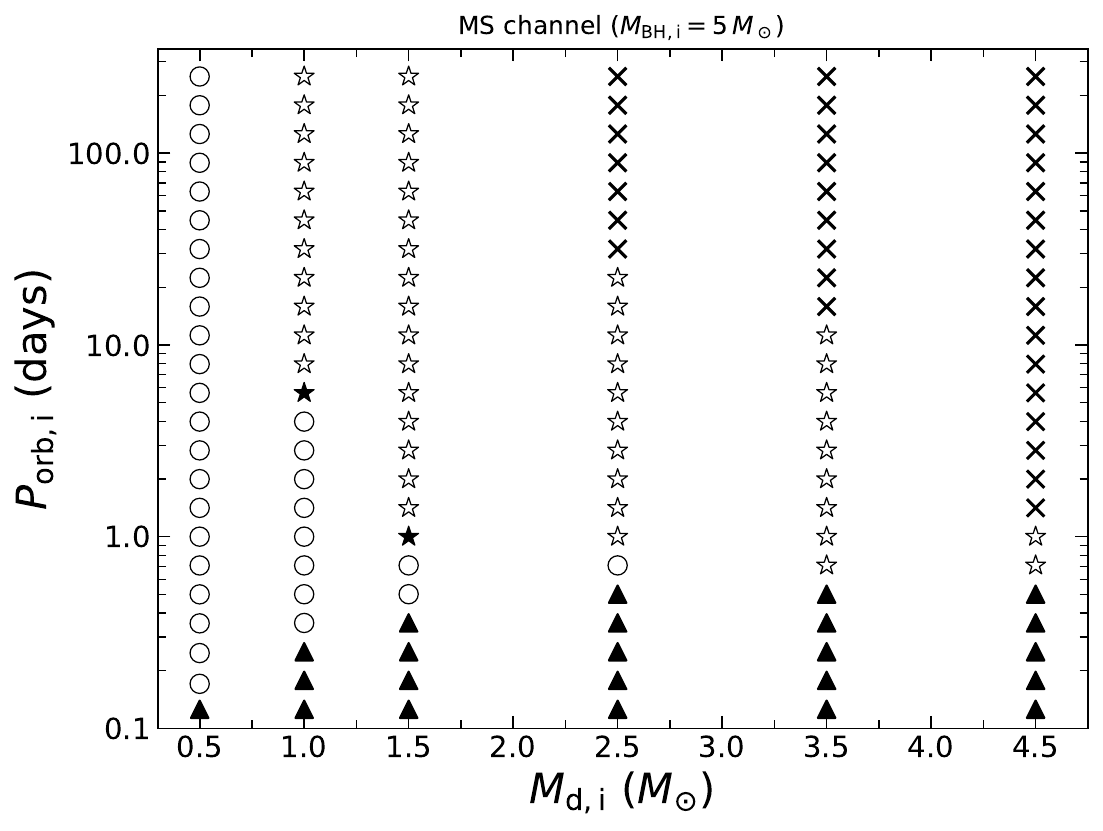}
\hfill
\includegraphics[width=0.48\textwidth,trim={0 0 0 0},clip]{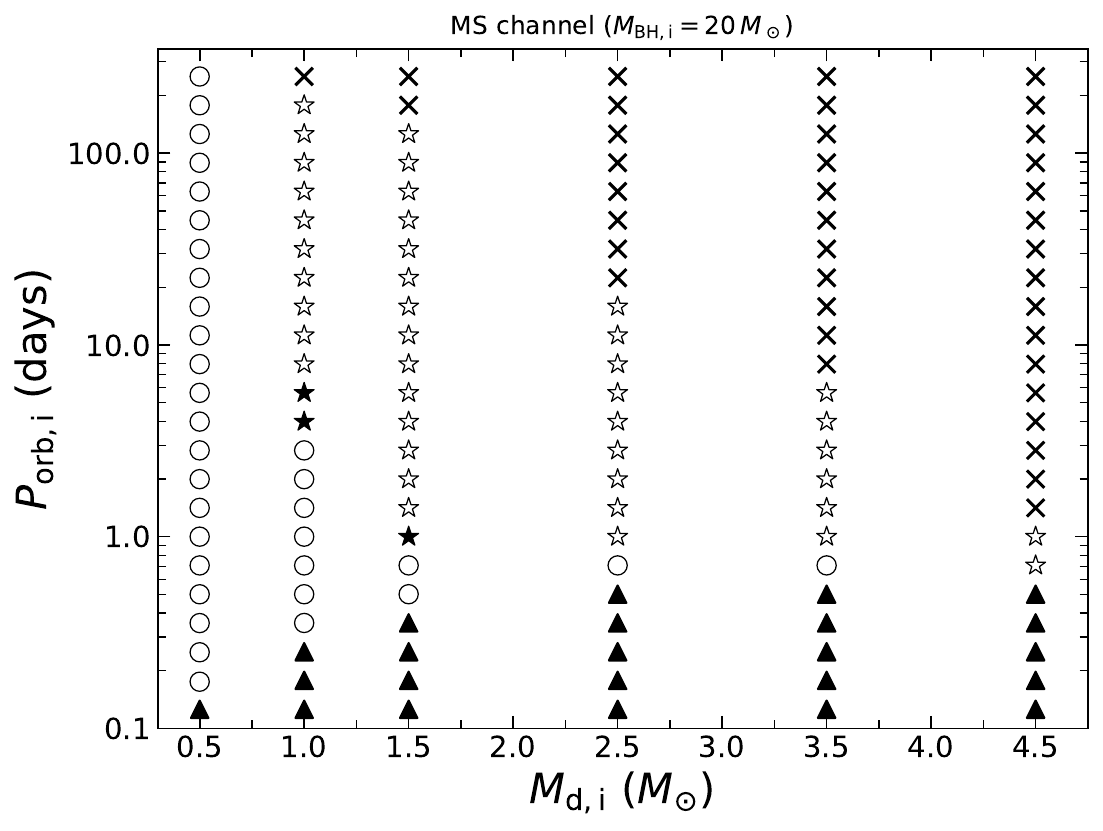}

\par\vspace{0.3cm}

\includegraphics[width=0.48\textwidth,trim={0 0 0 0},clip]{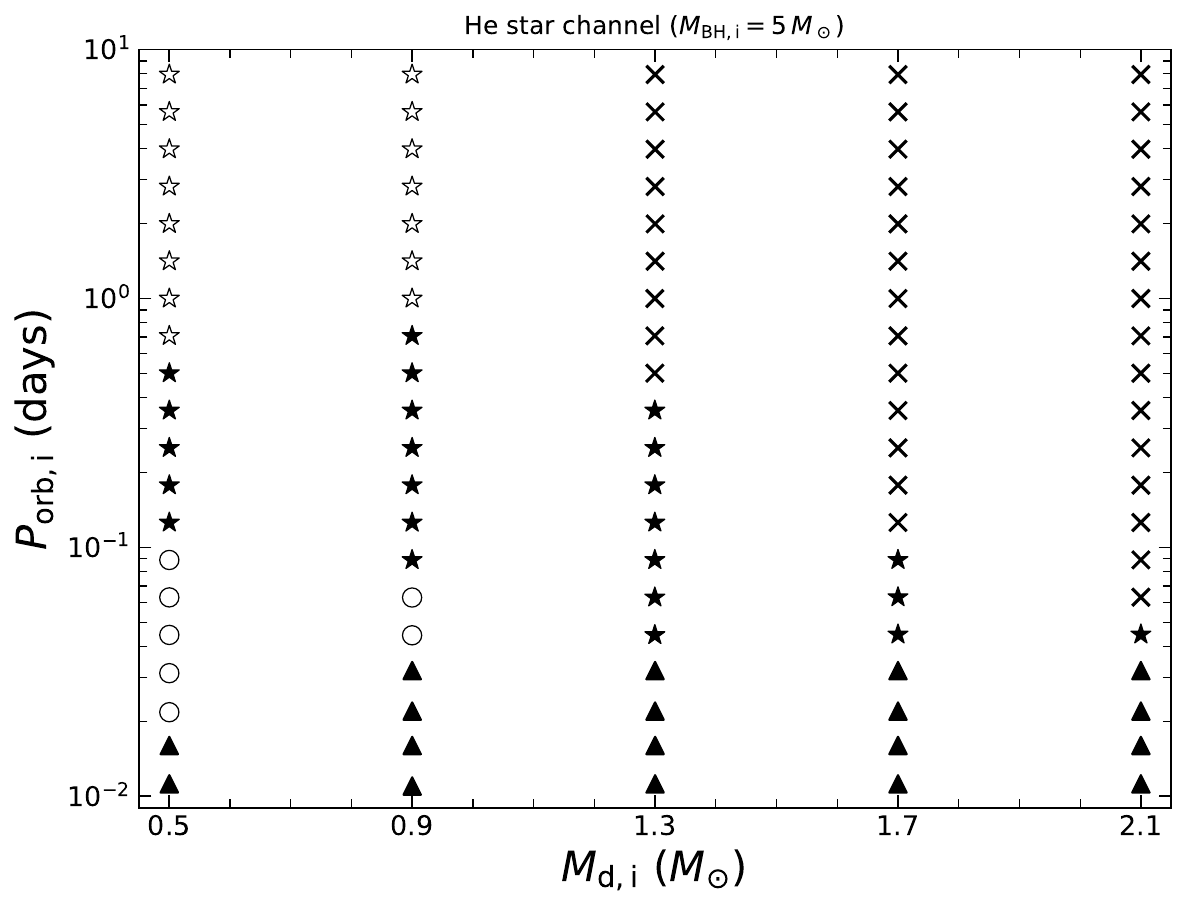}
\hfill
\includegraphics[width=0.48\textwidth,trim={0 0 0 0},clip]{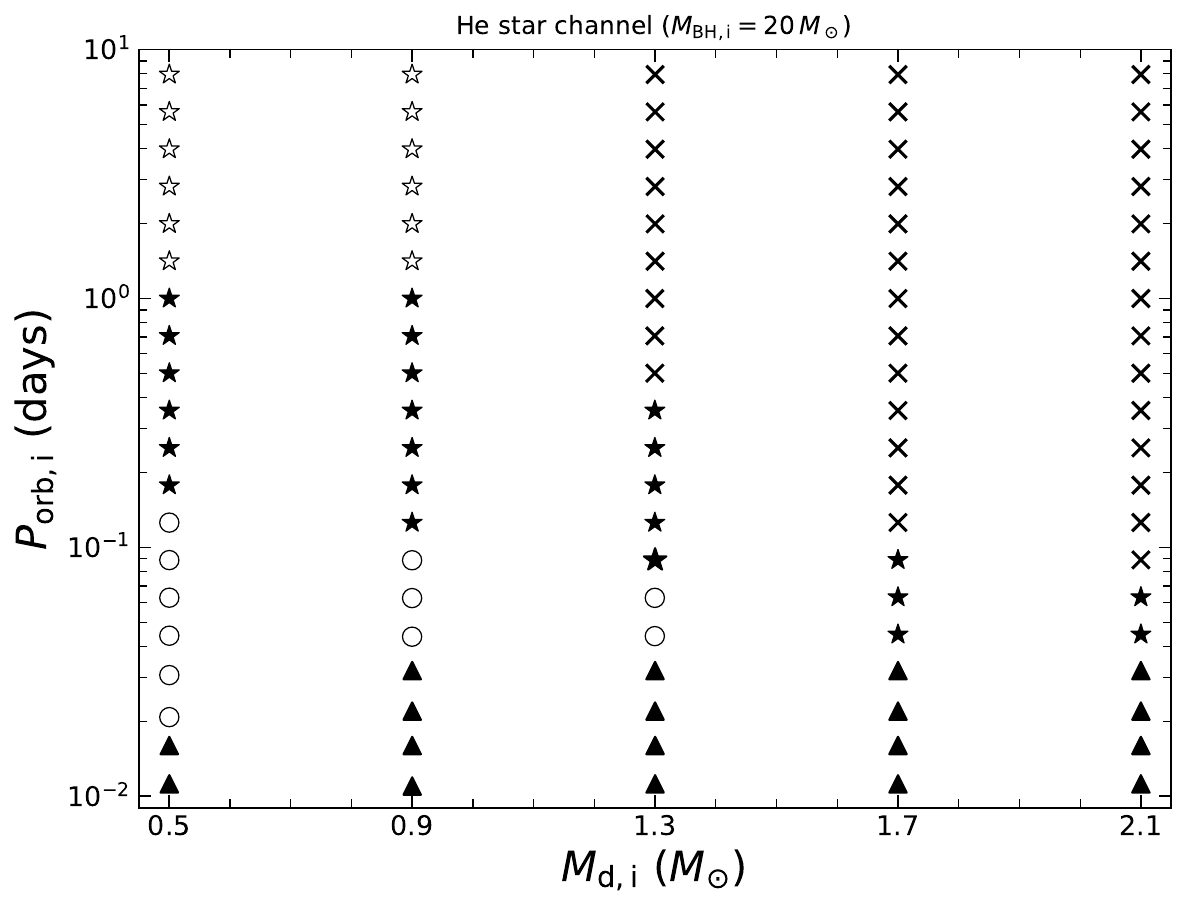}

\caption{Same as Figure 6, but for the parameter space 
that can evolve into detached BH--WD systems under 
different BH masses. The left and right panels 
correspond to fixed initial BH masses of $5$ and 
$20~M_\odot$, respectively. The top and bottom 
panels represent the MS and the He star channels, 
respectively.}
\label{fig:orbmass}
\end{figure*}

\subsection{Influence of BH Masses on the Parameter Space}
To get the parameter space of BH binaries that can evolve toward detached BH-WD systems, we adopt a constant initial BH mass of $10~M_\odot$. However, binary population synthesis simulations indicate that newborn BHs' masses are distributed over a range of $5-16~M_\odot$ in BH binaries with normal star companions \citep{shao19}.

In the MS channel, our simulations found that BH-MS binaries with $M_{\rm d,i}=1.0~M_{\odot}$ and $M_{\rm bh,i}=5~M_{\odot}$  can evolve toward detached BH-WD systems in an initial orbital-period range of $5.62-300~\rm days$, which is slightly wider than the corresponding range of $4.70-200~\rm days$ when $M_{\rm d,i}=1.0~M_{\odot}$ and $M_{\rm bh,i}=10~M_{\odot}$. If the initial BH mass is $M_{\rm bh,i}=20~M_{\odot}$, the initial orbital-period range narrows down to $3.98-180~\rm days$. In the He star channel, BH-He star binaries with $M_{\rm d,i}=1.3~M_{\odot}$ and $M_{\rm bh,i}=5~M_{\odot}$ can evolve into detached BH-WD systems in an initial orbital-period range of $0.045-0.38~\rm days$, which is also slightly wider than the one ($0.06-0.35~\rm days$) when $M_{\rm d,i}=1.3~M_{\odot}$ and $M_{\rm bh,i}=10~M_{\odot}$. To evolve toward detached BH-WD systems, the initial orbital periods are in the range of $0.08-0.35~\rm days$ for those BH-He star binaries with $M_{\rm d,i}=1.3~M_{\odot}$ and $M_{\rm bh,i}=20~M_{\odot}$. In Figure 10, we also summarize the initial parameter space of BH binaries that can evolve toward detached BH-WD systems when $M_{\rm bh,i}=5$ and $20~M_{\odot}$. Therefore, a high initial BH mass tends to reduce the initial orbital period range in the MS channel, but the influence of the initial BH masses on the initial orbital periods is trivial in the He star channel.

In the MS channel, the MB process is the dominant mechanism driving the mass transfer. For a fixed donor mass and initial orbital period, a heavier BH results in a larger orbital angular momentum $J=2\pi M_{\rm bh}M_{\rm d}a^2/[(M_{\rm bh}+M_{\rm d})P_{\rm orb}]$, where $a$ is the orbital separation. Meanwhile, a fixed rate ($\dot{J}_{\rm mb}$) of angular momentum loss due to the MB process naturally results in a longer evolutionary timescale $\tau_{\rm ev}=J/\dot{J}_{\rm mb}$ for a heavier BH. The longer timescale causes the donor star to develop a more massive He/CO core in a fixed initial orbital period. In the upper boundary of orbital periods, the more massive CO core exhibits a rapid change of central physical quantities, resulting in a minimum time step limit in the detailed stellar evolution model. In the lower boundary, the donor star with the more massive He/CO core can rapidly exhaust the H-rich envelope and decouple from the Roche lobe, resulting in the formation of a detached system. Therefore, both the maximum and minimum initial orbital periods that can form detached BH-WD systems decrease as the BH mass increases. 

In the He star channel, GR dominates the mass transfer of BH binaries. For a fixed He-star mass and initial orbital period, the merger timescale is shorter in the BH binary with a heavier BH. Therefore, the He star will develop a less massive CO core in the system with a heavier BH for the same initial orbital period. To strip the He-rich envelope in a shorter timescale through the mass transfer, the He star in the system with a heavier BH has to develop a more massive CO core, which requires a longer initial orbital period, corresponding to the bottom boundary of initial orbital periods. The upper limit of orbital periods originates from the achievement of the minimum time step limit. The influence of initial BH masses on the upper limit is very complicated. For a fixed initial orbital period, the short evolutionary timescale caused by a heavier BH before the RLOF tends to develop a less massive CO core. However, this short timescale naturally forms a thinner He envelope and produces a lower mass-transfer rate. Such a slow mass transfer results in a longer evolutionary timescale and a more massive CO core during the mass transfer of BH-He star binaries with a heavier BH. The central physical quantities of the more massive CO core will rapidly change in the stellar evolution model, resulting in the time step to reach the minimum limit. Therefore, it strongly depends on the total CO-core mass whether the time step can reach the minimum limit in the numerical calculations.

\section{Conclusion}
In this work, we systematically investigate the progenitor properties and initial parameter space of detached BH-WD binaries formed through isolated binary evolution. We employ the MESA code to model the formation of detached BH-WD systems evolved from BH-MS and BH-He star binaries. Our main conclusions are summarized as follows:
\begin{enumerate}
\item Adopting the CARB MB prescription proposed by \cite{van19}, BH-MS binaries with $M_{\rm bh,i}=10~M_\odot$, $M_{\rm d,i}=1.5~M_\odot$, and $P_{\rm orb,i}=0.9 -81~\rm days$ can eventually evolve into detached BH-WD systems, in which the WDs' masses are in the range of $0.15-0.26~M_\odot$. However, only those systems with initial orbital periods shorter than the bifurcation period can eventually evolve into UCXBs in a Hubble time. During the mass transfer, BH-MS binaries appear as normal X-ray sources with luminosities of $10^{35-38}~ \rm erg\,s^{-1}$. However, the system with $P_{\rm orb,i}=1.12~\rm days$  (which is equal to the bifurcation period) can evolve into a ULX in the UCXB stage.

\item BH-He star systems with $M_{\rm bh,i}=10~M_\odot$, $M_{\rm d,i}=1.3~M_\odot$, and $P_{\rm orb,i}=0.06-0.35~\rm days$ can ultimately produce detached BH-WD systems, which have massive WDs with masses of $0.68-0.84~M_\odot$. During the mass transfer, BH-He star binaries with $P_{\rm orb,i}=0.06-1.0~\rm days$ can appear as ULXs in relatively short timescales of $0.2-0.6~\rm Myr$.

\item When $M_{\rm bh,i}=10~M_\odot$, our detailed stellar evolution models show that BH-MS binaries with $M_{\rm d,i}=1.0-5.0~ M_\odot$ and $P_{\rm orb,i}\sim0.7-200~\rm days$ and BH-He star systems with $M_{\rm d,i}=0.32-2.3~ M_\odot$ and $P_{\rm orb,i}\sim0.04-10~\rm days$ are potential progenitors of detached BH-WD systems. In theory, those BH binaries with the same donor-star masses and long initial orbital periods could also evolve into detached BH-WD systems, but their evolution terminate due to the minimum timestep limit. Two BH-MS binaries with $(M_{\rm d,i}, P_{\rm orb,i})=(1.0~M_\odot, 5.6~\rm days)$ and $(1.5~M_\odot, 1.0~\rm day)$ can eventually evolve into compact detached BH-WD systems, which can merge in a Hubble time. Among BH-He star binaries that can evolve toward detached BH-WD systems, about 50\% of the systems can eventually evolve into compact detached BH-WD binaries. Compared with the MS channel, the He star channel has a significant advantage in forming compact detached BH-WD systems.

\item The MS channel can produce nascent detached BH-WD systems with WDs of $0.15-0.68~M_{\odot}$ and initial orbital periods of $8-4\times10^{4}~\rm hours$. However, the He star channel tends to form detached BH-WD systems with massive WDs and relatively narrow orbits, which have WDs of $0.32-0.95\, M_\odot$ and initial orbital periods of $\sim 1-2\times10^{3}~\rm hours$. We cannot produce detached BH-WD systems with massive WDs of $\ge1.0~M_\odot$ , which is primarily due to the minimum time step limit terminating in our simulations before the systems reach the detachment phase. Characterizing the parameter space of compact detached BH–WD systems (with orbital periods $\le0.2~\rm day$) is important for studying astrophysical phenomena such as ULXs, TDEs, low-frequency GW signals, and long gamma-ray bursts. In the MS channel, there exists a tight relation between orbital periods and He WDs' masses for detached BH-WD systems.

\item Compact detached BH-WD systems evolved from BH-MS binaries with $M_{\rm bh,i}=10~M_\odot$ and $M_{\rm d,i}=1.5~M_\odot$ can be detectable by LISA as low-frequency GW sources with SNR range of $11.2-209.2$. However, the maximum SNR of compact detached BH-WD systems evolved from BH-He star systems with $M_{\rm bh,i}=10~M_\odot$ and $M_{\rm d,i}=1.3~M_\odot$ exceeds 2000.

\item Because of the relation between orbital periods and WD masses, the He WDs' masses concentrate in a narrow range of $0.15-0.17~M_\odot$ for compact detached BH-WD systems. Therefore, the detection of low-frequency GW signals can accurately constrain BHs’ masses within 10\% in some compact detached BH-WD systems.

\item BH-MS binaries with higher mass BHs tends to form detached BH-WD binaries in a narrower range of initial orbital periods. However, the influence of the initial BH masses on the initial orbital periods is trivial in the He star channel.

\end{enumerate}

\vspace{2cm}

We appreciate the referee for a very careful reading and constructive comments that have led to the improvement of the manuscript. This work was partly supported by the National Natural Science Foundation of China (under Grants No. 12673038 and No. 12203051), the Natural Science Foundation of Shandong Province (Grant Nos. ZR2025MS43 and ZR2024QA226), and Taishan Scholars Program.




\bibliography{ref}

@ARTICLE{nels86,
       author = {{Nelson}, L.~A. and {Rappaport}, S.~A. and {Joss}, P.~C.},
        title = "{The Evolution of Ultrashort Period Binary Systems}",
      journal = {\apj},
         year = 1986,
        month = may,
       volume = {304},
        pages = {231},
          doi = {10.1086/164156},
       adsurl = {https://ui.adsabs.harvard.edu/abs/1986ApJ...304..231N}
}

@ARTICLE{nele10,
       author = {{Nelemans}, G. and {Jonker}, P.~G.},
        title = "{Ultra-compact (X-ray) binaries}",
      journal = {\nar},
         year = 2010,
        month = mar,
       volume = {54},
       number = {3-6},
        pages = {87-92},
          doi = {10.1016/j.newar.2010.09.021},
archivePrefix = {arXiv},
       eprint = {astro-ph/0605722},
 primaryClass = {astro-ph},
       adsurl = {https://ui.adsabs.harvard.edu/abs/2010NewAR..54...87N}
}

@ARTICLE{alth01,
       author = {{Althaus}, L.~G. and {Serenelli}, A.~M. and {Benvenuto}, O.~G.},
        title = "{Diffusion and the occurrence of hydrogen-shell flashes in helium white dwarf stars}",
      journal = {\mnras},
         year = 2001,
        month = may,
       volume = {323},
       number = {2},
        pages = {471-483},
          doi = {10.1046/j.1365-8711.2001.04227.x},
archivePrefix = {arXiv},
       eprint = {astro-ph/0012545},
 primaryClass = {astro-ph},
       adsurl = {https://scixplorer.org/abs/2001MNRAS.323..471A}
}

@ARTICLE{arma23,
       author = {{Armas Padilla}, M. and {Corral-Santana}, J.~M. and {Borghese}, A. and {C{\'u}neo}, V.~A. and {Mu{\~n}oz-Darias}, T. and {Casares}, J. and {Torres}, M.~A.~P.},
        title = "{UltraCompCAT: A comprehensive catalogue of ultra-compact and short orbital period X-ray binaries}",
      journal = {\aap},
         year = 2023,
        month = sep,
       volume = {677},
          eid = {A186},
        pages = {A186},
          doi = {10.1051/0004-6361/202346797},
archivePrefix = {arXiv},
       eprint = {2305.07691},
 primaryClass = {astro-ph.HE},
       adsurl = {https://ui.adsabs.harvard.edu/abs/2023A&A...677A.186A}
}

@ARTICLE{zhan26,
       author = {{Zhang}, Yi and {Xu}, Kun and {Chen}, Wen-Cong},
        title = "{Evolving toward tidal disruption events from black hole-white dwarf systems}",
      journal = {\prd},
         year = 2026,
        month = sep,
       volume = {114},
       number = {6},
          eid = {063055},
        pages = {063055},
          doi = {10.1103/d8n5-sd2r},
       adsurl = {https://ui.adsabs.harvard.edu/abs/2026PhRvD.114f3055Z}
}

@ARTICLE{tutu85,
       author = {{Tutukov}, A.~V. and {Fedorova}, A.~V. and {Ergma}, E.~V. and {Yungelson}, L.~R.},
        title = "{Evolution of Low-Mass Close Binaries - the Minimum Orbital Period}",
      journal = {Soviet Astronomy Letters},
         year = 1985,
        month = feb,
       volume = {11},
        pages = {52-56},
       adsurl = {https://ui.adsabs.harvard.edu/abs/1985SvAL...11...52T}
}

@ARTICLE{van05a,
       author = {{van der Sluys}, M.~V. and {Verbunt}, F. and {Pols}, O.~R.},
        title = "{Creating ultra-compact binaries in globular clusters through stable mass transfer}",
      journal = {\aap},
         year = 2005,
        month = feb,
       volume = {431},
        pages = {647-658},
          doi = {10.1051/0004-6361:20041777},
archivePrefix = {arXiv},
       eprint = {astro-ph/0411189},
 primaryClass = {astro-ph},
       adsurl = {https://ui.adsabs.harvard.edu/abs/2005A&A...431..647V}
}

@ARTICLE{van05b,
       author = {{van der Sluys}, M.~V. and {Verbunt}, F. and {Pols}, O.~R.},
        title = "{Reduced magnetic braking and the magnetic capture model for the formation of ultra-compact binaries}",
      journal = {\aap},
         year = 2005,
        month = sep,
       volume = {440},
       number = {3},
        pages = {973-979},
          doi = {10.1051/0004-6361:20052696},
archivePrefix = {arXiv},
       eprint = {astro-ph/0506375},
 primaryClass = {astro-ph},
       adsurl = {https://ui.adsabs.harvard.edu/abs/2005A&A...440..973V}
}

@ARTICLE{hopm04,
       author = {{Hopman}, Clovis and {Portegies Zwart}, Simon F. and {Alexander}, Tal},
        title = "{Ultraluminous X-Ray Sources as Intermediate-Mass Black Holes Fed by Tidally Captured Stars}",
      journal = {\apjl},
         year = 2004,
        month = apr,
       volume = {604},
       number = {2},
        pages = {L101-L104},
          doi = {10.1086/383616},
archivePrefix = {arXiv},
       eprint = {astro-ph/0312597},
 primaryClass = {astro-ph},
       adsurl = {https://ui.adsabs.harvard.edu/abs/2004ApJ...604L.101H}
}

@ARTICLE{pete64,
       author = {{Peters}, P.~C.},
        title = "{Gravitational Radiation and the Motion of Two Point Masses}",
      journal = {Physical Review},
         year = 1964,
        month = nov,
       volume = {136},
       number = {4B},
        pages = {1224-1232},
          doi = {10.1103/PhysRev.136.B1224},
       adsurl = {https://ui.adsabs.harvard.edu/abs/1964PhRv..136.1224P}
}

@ARTICLE{frye99,
       author = {{Fryer}, Chris L. and {Woosley}, S.~E. and {Herant}, Marc and {Davies}, Melvyn B.},
        title = "{Merging White Dwarf/Black Hole Binaries and Gamma-Ray Bursts}",
      journal = {\apj},
         year = 1999,
        month = aug,
       volume = {520},
       number = {2},
        pages = {650-660},
          doi = {10.1086/307467},
archivePrefix = {arXiv},
       eprint = {astro-ph/9808094},
 primaryClass = {astro-ph},
       adsurl = {https://ui.adsabs.harvard.edu/abs/1999ApJ...520..650F}
}

@ARTICLE{taur18,
       author = {{Tauris}, Thomas M.},
        title = "{Disentangling Coalescing Neutron-Star-White-Dwarf Binaries for LISA}",
      journal = {\prl},
         year = 2018,
        month = sep,
       volume = {121},
       number = {13},
          eid = {131105},
        pages = {131105},
          doi = {10.1103/PhysRevLett.121.131105},
archivePrefix = {arXiv},
       eprint = {1809.03504},
 primaryClass = {astro-ph.SR},
       adsurl = {https://ui.adsabs.harvard.edu/abs/2018PhRvL.121m1105T}
}

@ARTICLE{lomm05,
       author = {{Lommen}, D. and {Yungelson}, L. and {van den Heuvel}, E. and {Nelemans}, G. and {Portegies Zwart}, S.},
        title = "{Cygnus X-3 and the problem of the missing Wolf-Rayet X-ray binaries}",
      journal = {\aap},
         year = 2005,
        month = nov,
       volume = {443},
       number = {1},
        pages = {231-241},
          doi = {10.1051/0004-6361:20052824},
archivePrefix = {arXiv},
       eprint = {astro-ph/0507304},
 primaryClass = {astro-ph},
       adsurl = {https://ui.adsabs.harvard.edu/abs/2005A&A...443..231L}
}

@ARTICLE{drou23,
       author = {{Drout}, M.~R. and {G{\"o}tberg}, Y. and {Ludwig}, B.~A. and {Groh}, J.~H. and {de Mink}, S.~E. and {O'Grady}, A.~J.~G. and {Smith}, N.},
        title = "{An observed population of intermediate-mass helium stars that have been stripped in binaries}",
      journal = {Science},
         year = 2023,
        month = dec,
       volume = {382},
       number = {6676},
        pages = {1287-1291},
          doi = {10.1126/science.ade4970},
archivePrefix = {arXiv},
       eprint = {2307.00061},
 primaryClass = {astro-ph.SR},
       adsurl = {https://ui.adsabs.harvard.edu/abs/2023Sci...382.1287D}
}

@ARTICLE{deng21,
       author = {{Deng}, Zhu-Ling and {Li}, Xiang-Dong and {Gao}, Zhi-Fu and {Shao}, Yong},
        title = "{Evolution of LMXBs under Different Magnetic Braking Prescriptions}",
      journal = {\apj},
         year = 2021,
        month = mar,
       volume = {909},
       number = {2},
          eid = {174},
        pages = {174},
          doi = {10.3847/1538-4357/abe0b2},
archivePrefix = {arXiv},
       eprint = {2101.12427},
 primaryClass = {astro-ph.HE},
       adsurl = {https://ui.adsabs.harvard.edu/abs/2021ApJ...909..174D}
}

@ARTICLE{van21,
       author = {{Van}, Kenny X. and {Ivanova}, Natalia},
        title = "{Constraining Progenitors of Observed Low-mass X-ray Binaries Using Convection and Rotation-Boosted Magnetic Braking}",
      journal = {\apj},
         year = 2021,
        month = dec,
       volume = {922},
       number = {2},
          eid = {174},
        pages = {174},
          doi = {10.3847/1538-4357/ac236c},
archivePrefix = {arXiv},
       eprint = {2109.06814},
 primaryClass = {astro-ph.HE},
       adsurl = {https://ui.adsabs.harvard.edu/abs/2021ApJ...922..174V}
}

@ARTICLE{fabi75,
       author = {{Fabian}, A.~C. and {Pringle}, J.~E. and {Rees}, M.~J.},
        title = "{Tidal capture formation of binary systems and X-ray sources in globular clusters.}",
      journal = {\mnras},
         year = 1975,
        month = aug,
       volume = {172},
        pages = {15},
          doi = {10.1093/mnras/172.1.15P},
       adsurl = {https://ui.adsabs.harvard.edu/abs/1975MNRAS.172P..15F}
}

@ARTICLE{hut84,
       author = {{Hut}, P. and {Paczynski}, B.},
        title = "{Effects of encoounters with field stars on the evolution of low-mass semidetached binaries.}",
      journal = {\apj},
         year = 1984,
        month = sep,
       volume = {284},
        pages = {675-684},
          doi = {10.1086/162450},
       adsurl = {https://ui.adsabs.harvard.edu/abs/1984ApJ...284..675H}
}

@INPROCEEDINGS{yang26,
       author = {{Yang}, Yi Wei and {Kremer}, Kyle},
        title = "{Formation of Black Hole-White Dwarf X-ray Binaries in Globular Clusters}",
    booktitle = {American Astronomical Society Meeting Abstracts},
         year = 2026,
       series = {American Astronomical Society Meeting Abstracts},
       volume = {248},
        month = jul,
          eid = {202.03},
        pages = {202.03},
       adsurl = {https://ui.adsabs.harvard.edu/abs/2026AAS...24820203Y}
}

@BOOK{taur23,
       author = {{Tauris}, Thomas M. and {van den Heuvel}, Edward P.~J.},
        title = "{Physics of Binary Star Evolution. From Stars to X-ray Binaries and Gravitational Wave Sources}",
         year = 2023,
          doi = {10.48550/arXiv.2305.09388},
       adsurl = {https://ui.adsabs.harvard.edu/abs/2023pbse.book.....T}
}

@ARTICLE{mill15,
       author = {{Miller-Jones}, J.~C.~A. and {Strader}, J. and {Heinke}, C.~O. and {Maccarone}, T.~J. and {van den Berg}, M. and {Knigge}, C. and {Chomiuk}, L. and {Noyola}, E. and {Russell}, T.~D. and {Seth}, A.~C. and {Sivakoff}, G.~R.},
        title = "{Deep radio imaging of 47 Tuc identifies the peculiar X-ray source X9 as a new black hole candidate}",
      journal = {\mnras},
         year = 2015,
        month = nov,
       volume = {453},
       number = {4},
        pages = {3918-3931},
          doi = {10.1093/mnras/stv1869},
archivePrefix = {arXiv},
       eprint = {1509.02579},
 primaryClass = {astro-ph.HE},
       adsurl = {https://ui.adsabs.harvard.edu/abs/2015MNRAS.453.3918M}
}

@ARTICLE{bahr17,
       author = {{Bahramian}, Arash and {Heinke}, Craig O. and {Tudor}, Vlad and {Miller-Jones}, James C.~A. and {Bogdanov}, Slavko and {Maccarone}, Thomas J. and {Knigge}, Christian and {Sivakoff}, Gregory R. and {Chomiuk}, Laura and {Strader}, Jay and {Garcia}, Javier A. and {Kallman}, Timothy},
        title = "{The ultracompact nature of the black hole candidate X-ray binary 47 Tuc X9}",
      journal = {\mnras},
         year = 2017,
        month = may,
       volume = {467},
       number = {2},
        pages = {2199-2216},
          doi = {10.1093/mnras/stx166},
archivePrefix = {arXiv},
       eprint = {1702.02167},
 primaryClass = {astro-ph.HE},
       adsurl = {https://ui.adsabs.harvard.edu/abs/2017MNRAS.467.2199B}
}

@ARTICLE{tudo18,
       author = {{Tudor}, V. and {Miller-Jones}, J.~C.~A. and {Knigge}, C. and {Maccarone}, T.~J. and {Tauris}, T.~M. and {Bahramian}, A. and {Chomiuk}, L. and {Heinke}, C.~O. and {Sivakoff}, G.~R. and {Strader}, J. and {Plotkin}, R.~M. and {Soria}, R. and {Albrow}, M.~D. and {Anderson}, G.~E. and {van den Berg}, M. and {Bernardini}, F. and {Bogdanov}, S. and {Britt}, C.~T. and {Russell}, D.~M. and {Zurek}, D.~R.},
        title = "{HST spectrum and timing of the ultracompact X-ray binary candidate 47 Tuc X9}",
      journal = {\mnras},
         year = 2018,
        month = may,
       volume = {476},
       number = {2},
        pages = {1889-1908},
          doi = {10.1093/mnras/sty284},
archivePrefix = {arXiv},
       eprint = {1802.00161},
 primaryClass = {astro-ph.HE},
       adsurl = {https://ui.adsabs.harvard.edu/abs/2018MNRAS.476.1889T}
}

@ARTICLE{ma26,
       author = {{Ma}, Qian-Qi and {Zhang}, Jiachang and {Gu}, Wei-Min and {Li}, Zhiyuan and {Weng}, Shan-Shan and {Bao}, Tong},
        title = "{The first extragalactic ultra-compact X-ray binary: A candidate black hole-white dwarf system}",
      journal = {The Innovation},
         year = 2026,
        month = apr,
       volume = {7},
       number = {4},
          eid = {101181},
        pages = {101181},
          doi = {10.1016/j.xinn.2025.101181},
       adsurl = {https://ui.adsabs.harvard.edu/abs/2026Innov...701181M}
}

@ARTICLE{wang26,
       author = {{Wang}, Bo and {Liu}, Dongdong and {Guo}, Yunlang and {Chen}, Hailiang and {Chen}, Wen-Cong and {Han}, Zhanwen},
        title = "{Ultra-compact X-Ray Binaries: A Review}",
      journal = {Research in Astronomy and Astrophysics},
         year = 2026,
        month = nov,
       volume = {26},
       number = {11},
          eid = {112001},
        pages = {112001},
          doi = {10.1088/1674-4527/ae67a0},
archivePrefix = {arXiv},
       eprint = {2603.13813},
 primaryClass = {astro-ph.HE},
       adsurl = {https://ui.adsabs.harvard.edu/abs/2026RAA....26k2001W}
}

@ARTICLE{quas19,
       author = {{Quast}, M. and {Langer}, N. and {Tauris}, T.~M.},
        title = "{Mass transfer on a nuclear timescale in models of supergiant and ultra-luminous X-ray binaries}",
      journal = {\aap},
         year = 2019,
        month = aug,
       volume = {628},
          eid = {A19},
        pages = {A19},
          doi = {10.1051/0004-6361/201935453},
archivePrefix = {arXiv},
       eprint = {1903.04995},
 primaryClass = {astro-ph.SR},
       adsurl = {https://ui.adsabs.harvard.edu/abs/2019A&A...628A..19Q}
}

@ARTICLE{zhan24,
       author = {{Zhang}, Jiachang and {Bao}, Tong and {Li}, Zhiyuan},
        title = "{A Chandra search for periodic X-ray sources in the bulge of M31}",
      journal = {\mnras},
         year = 2024,
        month = may,
       volume = {530},
       number = {2},
        pages = {2096-2113},
          doi = {10.1093/mnras/stae1002},
archivePrefix = {arXiv},
       eprint = {2404.07432},
 primaryClass = {astro-ph.HE},
       adsurl = {https://ui.adsabs.harvard.edu/abs/2024MNRAS.530.2096Z}
}

@ARTICLE{istr14,
       author = {{Istrate}, A.~G. and {Tauris}, T.~M. and {Langer}, N.},
        title = "{The formation of low-mass helium white dwarfs orbiting pulsars . Evolution of low-mass X-ray binaries below the bifurcation period}",
      journal = {\aap},
         year = 2014,
        month = nov,
       volume = {571},
          eid = {A45},
        pages = {A45},
          doi = {10.1051/0004-6361/201424680},
archivePrefix = {arXiv},
       eprint = {1410.5470},
 primaryClass = {astro-ph.SR},
       adsurl = {https://ui.adsabs.harvard.edu/abs/2014A&A...571A..45I}
}

@ARTICLE{haaf12,
       author = {{van Haaften}, L.~M. and {Nelemans}, G. and {Voss}, R. and {Wood}, M.~A. and {Kuijpers}, J.},
        title = "{The evolution of ultracompact X-ray binaries}",
      journal = {\aap},
         year = 2012,
        month = jan,
       volume = {537},
          eid = {A104},
        pages = {A104},
          doi = {10.1051/0004-6361/201117880},
archivePrefix = {arXiv},
       eprint = {1111.5978},
 primaryClass = {astro-ph.SR},
       adsurl = {https://ui.adsabs.harvard.edu/abs/2012A&A...537A.104V}
}

@ARTICLE{dong18,
       author = {{Dong}, Yi-Ze and {Gu}, Wei-Min and {Liu}, Tong and {Wang}, Junfeng},
        title = "{A black hole-white dwarf compact binary model for long gamma-ray bursts without supernova association}",
      journal = {\mnras},
         year = 2018,
        month = mar,
       volume = {475},
       number = {1},
        pages = {L101-L105},
          doi = {10.1093/mnrasl/sly014},
archivePrefix = {arXiv},
       eprint = {1712.02556},
 primaryClass = {astro-ph.HE},
       adsurl = {https://ui.adsabs.harvard.edu/abs/2018MNRAS.475L.101D}
}

@ARTICLE{wils04,
       author = {{Wilson}, J.~R. and {Mathews}, G.~J.},
        title = "{White Dwarfs near Black Holes: A New Paradigm for Type I Supernovae}",
      journal = {\apj},
         year = 2004,
        month = jul,
       volume = {610},
       number = {1},
        pages = {368-377},
          doi = {10.1086/421449},
archivePrefix = {arXiv},
       eprint = {astro-ph/0307337},
 primaryClass = {astro-ph},
       adsurl = {https://ui.adsabs.harvard.edu/abs/2004ApJ...610..368W}
}

@ARTICLE{metz12,
       author = {{Metzger}, B.~D.},
        title = "{Nuclear-dominated accretion and subluminous supernovae from the merger of a white dwarf with a neutron star or black hole}",
      journal = {\mnras},
         year = 2012,
        month = jan,
       volume = {419},
       number = {1},
        pages = {827-840},
          doi = {10.1111/j.1365-2966.2011.19747.x},
archivePrefix = {arXiv},
       eprint = {1105.6096},
 primaryClass = {astro-ph.HE},
       adsurl = {https://ui.adsabs.harvard.edu/abs/2012MNRAS.419..827M}
}

@ARTICLE{kawa18,
       author = {{Kawana}, Kojiro and {Tanikawa}, Ataru and {Yoshida}, Naoki},
        title = "{Tidal disruption of a white dwarf by a black hole: the diversity of nucleosynthesis, explosion energy, and the fate of debris streams}",
      journal = {\mnras},
         year = 2018,
        month = jul,
       volume = {477},
       number = {3},
        pages = {3449-3460},
          doi = {10.1093/mnras/sty842},
archivePrefix = {arXiv},
       eprint = {1705.05526},
 primaryClass = {astro-ph.HE},
       adsurl = {https://ui.adsabs.harvard.edu/abs/2018MNRAS.477.3449K}
}

@ARTICLE{frag20,
       author = {{Fragione}, Giacomo and {Metzger}, Brian D. and {Perna}, Rosalba and {Leigh}, Nathan W.~C. and {Kocsis}, Bence},
        title = "{Electromagnetic transients and gravitational waves from white dwarf disruptions by stellar black holes in triple systems}",
      journal = {\mnras},
         year = 2020,
        month = jun,
       volume = {495},
       number = {1},
        pages = {1061-1072},
          doi = {10.1093/mnras/staa1192},
archivePrefix = {arXiv},
       eprint = {1908.00987},
 primaryClass = {astro-ph.HE},
       adsurl = {https://ui.adsabs.harvard.edu/abs/2020MNRAS.495.1061F}
}

@ARTICLE{amar23,
       author = {{Amaro-Seoane}, Pau and {Andrews}, Jeff and {Arca Sedda}, Manuel and {Askar}, Abbas and {Baghi}, Quentin and {Balasov}, Razvan and {Bartos}, Imre and {Bavera}, Simone S. and {Bellovary}, Jillian and {Berry}, Christopher P.~L. and {Berti}, Emanuele and {Bianchi}, Stefano and {Blecha}, Laura and {Blondin}, St{\'e}phane and {Bogdanovi{\'c}}, Tamara and {Boissier}, Samuel and {Bonetti}, Matteo and {Bonoli}, Silvia and {Bortolas}, Elisa and {Breivik}, Katelyn and {Capelo}, Pedro R. and {Caramete}, Laurentiu and {Cattorini}, Federico and {Charisi}, Maria and {Chaty}, Sylvain and {Chen}, Xian and {Chru{\'s}li{\'n}ska}, Martyna and {Chua}, Alvin J.~K. and {Church}, Ross and {Colpi}, Monica and {D'Orazio}, Daniel and {Danielski}, Camilla and {Davies}, Melvyn B. and {Dayal}, Pratika and {De Rosa}, Alessandra and {Derdzinski}, Andrea and {Destounis}, Kyriakos and {Dotti}, Massimo and {Du{\c{t}}an}, Ioana and {Dvorkin}, Irina and {Fabj}, Gaia and {Foglizzo}, Thierry and {Ford}, Saavik and {Fouvry}, Jean-Baptiste and {Franchini}, Alessia and {Fragos}, Tassos and {Fryer}, Chris and {Gaspari}, Massimo and {Gerosa}, Davide and {Graziani}, Luca and {Groot}, Paul and {Habouzit}, Melanie and {Haggard}, Daryl and {Haiman}, Zoltan and {Han}, Wen-Biao and {Istrate}, Alina and {Johansson}, Peter H. and {Khan}, Fazeel Mahmood and {Kimpson}, Tomas and {Kokkotas}, Kostas and {Kong}, Albert and {Korol}, Valeriya and {Kremer}, Kyle and {Kupfer}, Thomas and {Lamberts}, Astrid and {Larson}, Shane and {Lau}, Mike and {Liu}, Dongliang and {Lloyd-Ronning}, Nicole and {Lodato}, Giuseppe and {Lupi}, Alessandro and {Ma}, Chung-Pei and {Maccarone}, Tomas and {Mandel}, Ilya and {Mangiagli}, Alberto and {Mapelli}, Michela and {Mathis}, St{\'e}phane and {Mayer}, Lucio and {McGee}, Sean and {McKernan}, Berry and {Miller}, M. Coleman and {Mota}, David F. and {Mumpower}, Matthew and {Nasim}, Syeda S. and {Nelemans}, Gijs and {Noble}, Scott and {Pacucci}, Fabio and {Panessa}, Francesca and {Paschalidis}, Vasileios and {Pfister}, Hugo and {Porquet}, Delphine and {Quenby}, John and {Ricarte}, Angelo and {R{\"o}pke}, Friedrich K. and {Regan}, John and {Rosswog}, Stephan and {Ruiter}, Ashley and {Ruiz}, Milton and {Runnoe}, Jessie and {Schneider}, Raffaella and {Schnittman}, Jeremy and {Secunda}, Amy and {Sesana}, Alberto and {Seto}, Naoki and {Shao}, Lijing and {Shapiro}, Stuart and {Sopuerta}, Carlos and {Stone}, Nicholas C. and {Suvorov}, Arthur and {Tamanini}, Nicola and {Tamfal}, Tomas and {Tauris}, Thomas and {Temmink}, Karel and {Tomsick}, John and {Toonen}, Silvia and {Torres-Orjuela}, Alejandro and {Toscani}, Martina and {Tsokaros}, Antonios and {Unal}, Caner and {V{\'a}zquez-Aceves}, Ver{\'o}nica and {Valiante}, Rosa and {van Putten}, Maurice and {van Roestel}, Jan and {Vignali}, Christian and {Volonteri}, Marta and {Wu}, Kinwah and {Younsi}, Ziri and {Yu}, Shenghua and {Zane}, Silvia and {Zwick}, Lorenz and {Antonini}, Fabio and {Baibhav}, Vishal and {Barausse}, Enrico and {Bonilla Rivera}, Alexander and {Branchesi}, Marica and {Branduardi-Raymont}, Graziella and {Burdge}, Kevin and {Chakraborty}, Srija and {Cuadra}, Jorge and {Dage}, Kristen and {Davis}, Benjamin and {de Mink}, Selma E. and {Decarli}, Roberto and {Doneva}, Daniela and {Escoffier}, Stephanie and {Gandhi}, Poshak and {Haardt}, Francesco and {Lousto}, Carlos O. and {Nissanke}, Samaya and {Nordhaus}, Jason and {O'Shaughnessy}, Richard and {Portegies Zwart}, Simon and {Pound}, Adam and {Schussler}, Fabian and {Sergijenko}, Olga and {Spallicci}, Alessandro and {Vernieri}, Daniele and {Vigna-G{\'o}mez}, Alejandro},
        title = "{Astrophysics with the Laser Interferometer Space Antenna}",
      journal = {Living Reviews in Relativity},
         year = 2023,
        month = dec,
       volume = {26},
       number = {1},
          eid = {2},
        pages = {2},
          doi = {10.1007/s41114-022-00041-y},
archivePrefix = {arXiv},
       eprint = {2203.06016},
 primaryClass = {gr-qc},
       adsurl = {https://ui.adsabs.harvard.edu/abs/2023LRR....26....2A}
}

@ARTICLE{yang25a,
       author = {{Yang}, Xing-Peng and {Chen}, Wen-Cong},
        title = "{Formation of Binary Millisecond Pulsars with Helium White Dwarfs in a New Magnetic Braking Prescription}",
      journal = {\apj},
         year = 2025,
        month = dec,
       volume = {995},
       number = {1},
          eid = {99},
        pages = {99},
          doi = {10.3847/1538-4357/ae1ca5},
archivePrefix = {arXiv},
       eprint = {2511.05986},
 primaryClass = {astro-ph.HE},
       adsurl = {https://ui.adsabs.harvard.edu/abs/2025ApJ...995...99Y}
}

@ARTICLE{paxt11,
       author = {{Paxton}, Bill and {Bildsten}, Lars and {Dotter}, Aaron and {Herwig}, Falk and {Lesaffre}, Pierre and {Timmes}, Frank},
        title = "{Modules for Experiments in Stellar Astrophysics (MESA)}",
      journal = {\apjs},
         year = 2011,
        month = jan,
       volume = {192},
       number = {1},
          eid = {3},
        pages = {3},
          doi = {10.1088/0067-0049/192/1/3},
archivePrefix = {arXiv},
       eprint = {1009.1622},
 primaryClass = {astro-ph.SR},
       adsurl = {https://ui.adsabs.harvard.edu/abs/2011ApJS..192....3P}
}

@ARTICLE{paxt13,
       author = {{Paxton}, Bill and {Cantiello}, Matteo and {Arras}, Phil and {Bildsten}, Lars and {Brown}, Edward F. and {Dotter}, Aaron and {Mankovich}, Christopher and {Montgomery}, M.~H. and {Stello}, Dennis and {Timmes}, F.~X. and {Townsend}, Richard},
        title = "{Modules for Experiments in Stellar Astrophysics (MESA): Planets, Oscillations, Rotation, and Massive Stars}",
      journal = {\apjs},
         year = 2013,
        month = sep,
       volume = {208},
       number = {1},
          eid = {4},
        pages = {4},
          doi = {10.1088/0067-0049/208/1/4},
archivePrefix = {arXiv},
       eprint = {1301.0319},
 primaryClass = {astro-ph.SR},
       adsurl = {https://ui.adsabs.harvard.edu/abs/2013ApJS..208....4P}
}

@ARTICLE{paxt15,
       author = {{Paxton}, Bill and {Marchant}, Pablo and {Schwab}, Josiah and {Bauer}, Evan B. and {Bildsten}, Lars and {Cantiello}, Matteo and {Dessart}, Luc and {Farmer}, R. and {Hu}, H. and {Langer}, N. and {Townsend}, R.~H.~D. and {Townsley}, Dean M. and {Timmes}, F.~X.},
        title = "{Modules for Experiments in Stellar Astrophysics (MESA): Binaries, Pulsations, and Explosions}",
      journal = {\apjs},
         year = 2015,
        month = sep,
       volume = {220},
       number = {1},
          eid = {15},
        pages = {15},
          doi = {10.1088/0067-0049/220/1/15},
archivePrefix = {arXiv},
       eprint = {1506.03146},
 primaryClass = {astro-ph.SR},
       adsurl = {https://ui.adsabs.harvard.edu/abs/2015ApJS..220...15P}
}

@ARTICLE{paxt18,
       author = {{Paxton}, Bill and {Schwab}, Josiah and {Bauer}, Evan B. and {Bildsten}, Lars and {Blinnikov}, Sergei and {Duffell}, Paul and {Farmer}, R. and {Goldberg}, Jared A. and {Marchant}, Pablo and {Sorokina}, Elena and {Thoul}, Anne and {Townsend}, Richard H.~D. and {Timmes}, F.~X.},
        title = "{Modules for Experiments in Stellar Astrophysics (MESA): Convective Boundaries, Element Diffusion, and Massive Star Explosions}",
      journal = {\apjs},
         year = 2018,
        month = feb,
       volume = {234},
       number = {2},
          eid = {34},
        pages = {34},
          doi = {10.3847/1538-4365/aaa5a8},
archivePrefix = {arXiv},
       eprint = {1710.08424},
 primaryClass = {astro-ph.SR},
       adsurl = {https://ui.adsabs.harvard.edu/abs/2018ApJS..234...34P}
}

@ARTICLE{paxt19,
       author = {{Paxton}, Bill and {Smolec}, R. and {Schwab}, Josiah and {Gautschy}, A. and {Bildsten}, Lars and {Cantiello}, Matteo and {Dotter}, Aaron and {Farmer}, R. and {Goldberg}, Jared A. and {Jermyn}, Adam S. and {Kanbur}, S.~M. and {Marchant}, Pablo and {Thoul}, Anne and {Townsend}, Richard H.~D. and {Wolf}, William M. and {Zhang}, Michael and {Timmes}, F.~X.},
        title = "{Modules for Experiments in Stellar Astrophysics (MESA): Pulsating Variable Stars, Rotation, Convective Boundaries, and Energy Conservation}",
      journal = {\apjs},
         year = 2019,
        month = jul,
       volume = {243},
       number = {1},
          eid = {10},
        pages = {10},
          doi = {10.3847/1538-4365/ab2241},
archivePrefix = {arXiv},
       eprint = {1903.01426},
 primaryClass = {astro-ph.SR},
       adsurl = {https://ui.adsabs.harvard.edu/abs/2019ApJS..243...10P}
}

@ARTICLE{gleb09,
       author = {{Glebbeek}, E. and {Gaburov}, E. and {de Mink}, S.~E. and {Pols}, O.~R. and {Portegies Zwart}, S.~F.},
        title = "{The evolution of runaway stellar collision products}",
      journal = {\aap},
         year = 2009,
        month = apr,
       volume = {497},
       number = {1},
        pages = {255-264},
          doi = {10.1051/0004-6361/200810425},
archivePrefix = {arXiv},
       eprint = {0902.1753},
 primaryClass = {astro-ph.SR},
       adsurl = {https://ui.adsabs.harvard.edu/abs/2009A&A...497..255G}
}

@ARTICLE{vict15,
       author = {{R{\'e}ville}, Victor and {Brun}, Allan Sacha and {Matt}, Sean P. and {Strugarek}, Antoine and {Pinto}, Rui F.},
        title = "{The Effect of Magnetic Topology on Thermally Driven Wind: Toward a General Formulation of the Braking Law}",
      journal = {\apj},
         year = 2015,
        month = jan,
       volume = {798},
       number = {2},
          eid = {116},
        pages = {116},
          doi = {10.1088/0004-637X/798/2/116},
archivePrefix = {arXiv},
       eprint = {1410.8746},
 primaryClass = {astro-ph.SR},
       adsurl = {https://ui.adsabs.harvard.edu/abs/2015ApJ...798..116R}
}

@ARTICLE{van19,
       author = {{Van}, Kenny X. and {Ivanova}, Natalia},
        title = "{Evolving LMXBs: CARB Magnetic Braking}",
      journal = {\apjl},
         year = 2019,
        month = dec,
       volume = {886},
       number = {2},
          eid = {L31},
        pages = {L31},
          doi = {10.3847/2041-8213/ab571c},
archivePrefix = {arXiv},
       eprint = {1911.05790},
 primaryClass = {astro-ph.SR},
       adsurl = {https://ui.adsabs.harvard.edu/abs/2019ApJ...886L..31V}
}

@ARTICLE{xuan25,
       author = {{Xuan}, Zeyuan and {Shariat}, Cheyanne and {Naoz}, Smadar},
        title = "{From Wide Triples to Ultracompact X-ray Binaries: Multimessenger Signatures of Dynamically Formed Black Hole─White Dwarf Systems in the LISA Band}",
      journal = {\apj},
         year = 2025,
        month = dec,
       volume = {995},
       number = {1},
          eid = {27},
        pages = {27},
          doi = {10.3847/1538-4357/ae160e},
archivePrefix = {arXiv},
       eprint = {2508.13264},
 primaryClass = {astro-ph.HE},
       adsurl = {https://ui.adsabs.harvard.edu/abs/2025ApJ...995...27X}
}

@ARTICLE{yang25,
       author = {{Yang}, Xing-Peng and {Xu}, Kun and {Gao}, Zhi-Fu and {Jiang}, Long and {Chen}, Wen-Cong},
        title = "{Formation of a Possible Black-hole Ultracompact X-Ray Binary with the Shortest Orbital Period}",
      journal = {\apj},
         year = 2025,
        month = jun,
       volume = {986},
       number = {2},
          eid = {219},
        pages = {219},
          doi = {10.3847/1538-4357/add479},
archivePrefix = {arXiv},
       eprint = {2505.12689},
 primaryClass = {astro-ph.HE},
       adsurl = {https://ui.adsabs.harvard.edu/abs/2025ApJ...986..219Y}
}

@ARTICLE{chen20,
       author = {{Chen}, Wen-Cong},
        title = "{Compact Intermediate-mass Black Hole X-Ray Binaries: Potential LISA Sources?}",
      journal = {\apj},
         year = 2020,
        month = jun,
       volume = {896},
       number = {2},
          eid = {129},
        pages = {129},
          doi = {10.3847/1538-4357/ab9017},
archivePrefix = {arXiv},
       eprint = {2005.01064},
 primaryClass = {astro-ph.HE},
       adsurl = {https://ui.adsabs.harvard.edu/abs/2020ApJ...896..129C}
}

@ARTICLE{qin24,
       author = {{Qin}, Ke and {Xu}, Kun and {Liu}, Dong-Dong and {Jiang}, Long and {Wang}, Bo and {Chen}, Wen-Cong},
        title = "{Black Hole Ultracompact X-Ray Binaries as Galactic Low-frequency Gravitational Wave Sources: The He Star Channel}",
      journal = {\apj},
         year = 2024,
        month = jan,
       volume = {961},
       number = {1},
          eid = {110},
        pages = {110},
          doi = {10.3847/1538-4357/ad12d3},
archivePrefix = {arXiv},
       eprint = {2311.15590},
 primaryClass = {astro-ph.HE},
       adsurl = {https://ui.adsabs.harvard.edu/abs/2024ApJ...961..110Q}
}

@ARTICLE{qin23,
       author = {{Qin}, Ke and {Jiang}, Long and {Chen}, Wen-Cong},
        title = "{Black Hole Ultracompact X-Ray Binaries: Galactic Low-frequency Gravitational Wave Sources}",
      journal = {\apj},
         year = 2023,
        month = feb,
       volume = {944},
       number = {1},
          eid = {83},
        pages = {83},
          doi = {10.3847/1538-4357/acb340},
archivePrefix = {arXiv},
       eprint = {2301.06243},
 primaryClass = {astro-ph.HE},
       adsurl = {https://ui.adsabs.harvard.edu/abs/2023ApJ...944...83Q}
}

@ARTICLE{iben90,
       author = {{Iben}, Jr., Icko},
        title = "{On the Consequences of Low-Mass White Dwarf Mergers}",
      journal = {\apj},
         year = 1990,
        month = apr,
       volume = {353},
        pages = {215},
          doi = {10.1086/168609},
       adsurl = {https://ui.adsabs.harvard.edu/abs/1990ApJ...353..215I}
}

@ARTICLE{yung08,
       author = {{Yungelson}, L.~R.},
        title = "{Evolution of low-mass helium stars in semidetached binaries}",
      journal = {Astronomy Letters},
         year = 2008,
        month = sep,
       volume = {34},
       number = {9},
        pages = {620-634},
          doi = {10.1134/S1063773708090053},
archivePrefix = {arXiv},
       eprint = {0804.2780},
 primaryClass = {astro-ph},
       adsurl = {https://ui.adsabs.harvard.edu/abs/2008AstL...34..620Y}
}

@ARTICLE{han02,
       author = {{Han}, Z. and {Podsiadlowski}, Ph. and {Maxted}, P.~F.~L. and {Marsh}, T.~R. and {Ivanova}, N.},
        title = "{The origin of subdwarf B stars - I. The formation channels}",
      journal = {\mnras},
         year = 2002,
        month = oct,
       volume = {336},
       number = {2},
        pages = {449-466},
          doi = {10.1046/j.1365-8711.2002.05752.x},
archivePrefix = {arXiv},
       eprint = {astro-ph/0206130},
 primaryClass = {astro-ph},
       adsurl = {https://ui.adsabs.harvard.edu/abs/2002MNRAS.336..449H}
}

@ARTICLE{hill75,
       author = {{Hills}},
        title = "{Possible power source of Seyfert galaxies and QSOs}",
      journal = {\nat},
         year = 1975,
        month = mar,
       volume = {254},
       number = {5498},
        pages = {295-298},
          doi = {10.1038/254295a0},
       adsurl = {https://ui.adsabs.harvard.edu/abs/1975Natur.254..295H}
}

@ARTICLE{rees88,
       author = {{Rees}, Martin J.},
        title = "{Tidal disruption of stars by black holes of {}10$^{6}$-{}10$^{8}$ solar masses in nearby galaxies}",
      journal = {\nat},
         year = 1988,
        month = jun,
       volume = {333},
       number = {6173},
        pages = {523-528},
          doi = {10.1038/333523a0},
       adsurl = {https://ui.adsabs.harvard.edu/abs/1988Natur.333..523R}
}

@ARTICLE{yama24,
       author = {{Yamaguchi}, Natsuko and {El-Badry}, Kareem and {Rees}, Natalie R. and {Shahaf}, Sahar and {Mazeh}, Tsevi and {Andrae}, Ren{\'r}},
        title = "{Wide Post-common Envelope Binaries from Gaia: Orbit Validation and Formation Models}",
      journal = {\pasp},
         year = 2024,
        month = aug,
       volume = {136},
       number = {8},
          eid = {084202},
        pages = {084202},
          doi = {10.1088/1538-3873/ad6809},
archivePrefix = {arXiv},
       eprint = {2405.06020},
 primaryClass = {astro-ph.SR},
       adsurl = {https://ui.adsabs.harvard.edu/abs/2024PASP..136h4202Y}
}

@ARTICLE{ivan10,
       author = {{Ivanova}, N. and {Chaichenets}, S. and {Fregeau}, J. and {Heinke}, C.~O. and {Lombardi}, Jr., J.~C. and {Woods}, T.~E.},
        title = "{Formation of Black Hole X-ray Binaries in Globular Clusters}",
      journal = {\apj},
         year = 2010,
        month = jul,
       volume = {717},
       number = {2},
        pages = {948-957},
          doi = {10.1088/0004-637X/717/2/948},
archivePrefix = {arXiv},
       eprint = {1001.1767},
 primaryClass = {astro-ph.HE},
       adsurl = {https://ui.adsabs.harvard.edu/abs/2010ApJ...717..948I}
}

@ARTICLE{woos19,
       author = {{Woosley}, S.~E.},
        title = "{The Evolution of Massive Helium Stars, Including Mass Loss}",
      journal = {\apj},
         year = 2019,
        month = jun,
       volume = {878},
       number = {1},
          eid = {49},
        pages = {49},
          doi = {10.3847/1538-4357/ab1b41},
archivePrefix = {arXiv},
       eprint = {1901.00215},
 primaryClass = {astro-ph.SR},
       adsurl = {https://ui.adsabs.harvard.edu/abs/2019ApJ...878...49W}
}

@ARTICLE{dewi02,
       author = {{Dewi}, J.~D.~M. and {Pols}, O.~R. and {Savonije}, G.~J. and {van den Heuvel}, E.~P.~J.},
        title = "{The evolution of naked helium stars with a neutron star companion in close binary systems}",
      journal = {\mnras},
         year = 2002,
        month = apr,
       volume = {331},
       number = {4},
        pages = {1027-1040},
          doi = {10.1046/j.1365-8711.2002.05257.x},
archivePrefix = {arXiv},
       eprint = {astro-ph/0201239},
 primaryClass = {astro-ph},
       adsurl = {https://ui.adsabs.harvard.edu/abs/2002MNRAS.331.1027D}
}

@ARTICLE{nara95,
       author = {{Narayan}, Ramesh and {Yi}, Insu},
        title = "{Advection-dominated Accretion: Self-Similarity and Bipolar Outflows}",
      journal = {\apj},
         year = 1995,
        month = may,
       volume = {444},
        pages = {231},
          doi = {10.1086/175599},
archivePrefix = {arXiv},
       eprint = {astro-ph/9411058},
 primaryClass = {astro-ph},
       adsurl = {https://ui.adsabs.harvard.edu/abs/1995ApJ...444..231N}
}

@ARTICLE{kord02,
       author = {{K{\"o}rding}, E. and {Falcke}, H. and {Markoff}, S.},
        title = "{Population X: Are the super-Eddington X-ray sources beamed jets in microblazars or intermediate mass black holes?}",
      journal = {\aap},
         year = 2002,
        month = jan,
       volume = {382},
        pages = {L13-L16},
          doi = {10.1051/0004-6361:20011776},
archivePrefix = {arXiv},
       eprint = {astro-ph/0112385},
 primaryClass = {astro-ph},
       adsurl = {https://ui.adsabs.harvard.edu/abs/2002A&A...382L..13K}
}

@ARTICLE{taur17,
       author = {{Tauris}, T.~M. and {Kramer}, M. and {Freire}, P.~C.~C. and {Wex}, N. and {Janka}, H.-T. and {Langer}, N. and {Podsiadlowski}, Ph. and {Bozzo}, E. and {Chaty}, S. and {Kruckow}, M.~U. and {van den Heuvel}, E.~P.~J. and {Antoniadis}, J. and {Breton}, R.~P. and {Champion}, D.~J.},
        title = "{Formation of Double Neutron Star Systems}",
      journal = {\apj},
         year = 2017,
        month = sep,
       volume = {846},
       number = {2},
          eid = {170},
        pages = {170},
          doi = {10.3847/1538-4357/aa7e89},
archivePrefix = {arXiv},
       eprint = {1706.09438},
 primaryClass = {astro-ph.HE},
       adsurl = {https://ui.adsabs.harvard.edu/abs/2017ApJ...846..170T}
}

@ARTICLE{chur17,
       author = {{Church}, Ross P. and {Strader}, Jay and {Davies}, Melvyn B. and {Bobrick}, Alexey},
        title = "{Formation Constraints Indicate a Black Hole Accretor in 47 Tuc X9}",
      journal = {\apjl},
         year = 2017,
        month = dec,
       volume = {851},
       number = {1},
          eid = {L4},
        pages = {L4},
          doi = {10.3847/2041-8213/aa9aeb},
archivePrefix = {arXiv},
       eprint = {1801.00796},
 primaryClass = {astro-ph.HE},
       adsurl = {https://ui.adsabs.harvard.edu/abs/2017ApJ...851L...4C}
}

@INPROCEEDINGS{yang25b,
       author = {{Yang}, Yi Wei and {Kremer}, Kyle},
        title = "{Formation of Black Hole-White Dwarf X-ray Binaries in Globular Clusters}",
    booktitle = {American Astronomical Society Meeting Abstracts \#245},
         year = 2025,
       series = {American Astronomical Society Meeting Abstracts},
       volume = {245},
        month = jan,
          eid = {104.07},
        pages = {104.07},
       adsurl = {https://ui.adsabs.harvard.edu/abs/2025AAS...24510407Y}
}

@ARTICLE{shao19,
       author = {{Shao}, Yong and {Li}, Xiang-Dong},
        title = "{Population Synthesis of Black Hole Binaries with Normal-star Companions. I. Detached Systems}",
      journal = {\apj},
         year = 2019,
        month = nov,
       volume = {885},
       number = {2},
          eid = {151},
        pages = {151},
          doi = {10.3847/1538-4357/ab4816},
archivePrefix = {arXiv},
       eprint = {1909.11328},
 primaryClass = {astro-ph.SR},
       adsurl = {https://ui.adsabs.harvard.edu/abs/2019ApJ...885..151S}
}

@ARTICLE{ruan20,
       author = {{Ruan}, Wen-Hong and {Liu}, Chang and {Guo}, Zong-Kuan and {Wu}, Yue-Liang and {Cai}, Rong-Gen},
        title = "{The LISA-Taiji network}",
      journal = {Nature Astronomy},
         year = 2020,
        month = feb,
       volume = {4},
        pages = {108-109},
          doi = {10.1038/s41550-019-1008-4},
archivePrefix = {arXiv},
       eprint = {2002.03603},
 primaryClass = {gr-qc},
       adsurl = {https://ui.adsabs.harvard.edu/abs/2020NatAs...4..108R}
}

@ARTICLE{robs19,
   title={The construction and use of LISA sensitivity curves},
   volume={36},
   ISSN={1361-6382},
   url={http://dx.doi.org/10.1088/1361-6382/ab1101},
   DOI={10.1088/1361-6382/ab1101},
   number={10},
   journal={Classical and Quantum Gravity},
   publisher={IOP Publishing},
   author={Robson, Travis and Cornish, Neil J and Liu, Chang},
   year={2019},
   month=apr, pages={105011} 
}

@ARTICLE{wang19,
       author = {{Wang}, Hai-Tian and {Jiang}, Zhen and {Sesana}, Alberto and {Barausse}, Enrico and {Huang}, Shun-Jia and {Wang}, Yi-Fan and {Feng}, Wen-Fan and {Wang}, Yan and {Hu}, Yi-Ming and {Mei}, Jianwei and {Luo}, Jun},
        title = "{Science with the TianQin observatory: Preliminary results on massive black hole binaries}",
      journal = {\prd},
         year = 2019,
        month = aug,
       volume = {100},
       number = {4},
          eid = {043003},
        pages = {043003},
          doi = {10.1103/PhysRevD.100.043003},
archivePrefix = {arXiv},
       eprint = {1902.04423},
 primaryClass = {astro-ph.HE},
       adsurl = {https://ui.adsabs.harvard.edu/abs/2019PhRvD.100d3003W}
}

@INPROCEEDINGS{tint06,
       author = {{Tinto}, Massimo and {Kr{\'o}lak}, Andrzej},
        title = "{Resolving Signals in the LISA Data}",
    booktitle = {The Tenth Marcel Grossmann Meeting.  On recent developments in theoretical and experimental general relativity, gravitation and relativistic field theories},
         year = 2006,
       editor = {{Novello}, M{\'a}rio and {Perez Bergliaffa}, Santiago and {Ruffini}, Remo},
        month = feb,
        pages = {2022},
          doi = {10.1142/9789812704030_0262},
       adsurl = {https://ui.adsabs.harvard.edu/abs/2006tmgm.meet.2022T}
}

@ARTICLE{taur99,
       author = {{Tauris}, Thomas M. and {Savonije}, Gerrit J.},
        title = "{Formation of millisecond pulsars. I. Evolution of low-mass X-ray binaries with P\_orb> 2 days}",
      journal = {\aap},
         year = 1999,
        month = oct,
       volume = {350},
        pages = {928-944},
          doi = {10.48550/arXiv.astro-ph/9909147},
archivePrefix = {arXiv},
       eprint = {astro-ph/9909147},
 primaryClass = {astro-ph},
       adsurl = {https://ui.adsabs.harvard.edu/abs/1999A&A...350..928T}
}

@ARTICLE{istr16,
       author = {{Istrate}, A.~G. and {Marchant}, P. and {Tauris}, T.~M. and {Langer}, N. and {Stancliffe}, R.~J. and {Grassitelli}, L.},
        title = "{Models of low-mass helium white dwarfs including gravitational settling, thermal and chemical diffusion, and rotational mixing}",
      journal = {\aap},
         year = 2016,
        month = oct,
       volume = {595},
          eid = {A35},
        pages = {A35},
          doi = {10.1051/0004-6361/201628874},
archivePrefix = {arXiv},
       eprint = {1606.04947},
 primaryClass = {astro-ph.SR},
       adsurl = {https://ui.adsabs.harvard.edu/abs/2016A&A...595A..35I}
}

@ARTICLE{savo87,
       author = {{Savonije}, G.~J.},
        title = "{A determination of the white-dwarf masses in wide binary radio-pulsar systems}",
      journal = {\nat},
         year = 1987,
        month = jan,
       volume = {325},
       number = {6103},
        pages = {416-418},
          doi = {10.1038/325416a0},
       adsurl = {https://ui.adsabs.harvard.edu/abs/1987Natur.325..416S}
}

@ARTICLE{rapp95,
       author = {{Rappaport}, S. and {Podsiadlowski}, Ph. and {Joss}, P.~C. and {Di Stefano}, R. and {Han}, Z.},
        title = "{The relation between white dwarf mass and orbital period in wide binary radio pulsars}",
      journal = {\mnras},
         year = 1995,
        month = apr,
       volume = {273},
       number = {3},
        pages = {731-741},
          doi = {10.1093/mnras/273.3.731},
       adsurl = {https://ui.adsabs.harvard.edu/abs/1995MNRAS.273..731R}
}
\bibliographystyle{aasjournal}

\end{document}